\documentclass[journal]{IEEEtran}

\IEEEoverridecommandlockouts

\usepackage[T1]{fontenc}
\usepackage{amsmath,amssymb,amsfonts,mathtools}
\usepackage{mathrsfs}

\usepackage{graphicx,booktabs,array,multirow}
\usepackage{cite,url,microtype}
\usepackage{soul,tikz}

\newcommand{\g}{\textnormal{\textsl{g}}}

\newcommand{\norm}[1]{\left\|#1\right\|}

\newcommand{\cC}{{\mathcal C}}
\newcommand{\cD}{{\mathcal D}}

\newcommand{\cK}{{\mathcal K}}

\newcommand{\cM}{{\mathcal M}}
\newcommand{\cN}{{\mathcal N}}

\newcommand{\cT}{{\mathcal T}}
\newcommand{\cU}{{\mathcal U}}

\newcommand{\cX}{{\mathcal X}}

\newcommand{\SO}{\mathsf{SO}}

\newcommand{\eqdef}{\mathrel{\mathop:}=}

\newcommand{\R}{\mathbb R}

\newcommand{\col}[1]{\mathrm{col}\!\left(#1\right)}

\DeclareMathOperator{\rank}{rank}

\makeatletter
  \renewcommand*\env@matrix[1][*\c@MaxMatrixCols c]{%
	\hskip -\arraycolsep
	\let\@ifnextchar\new@ifnextchar
	\array{#1}}
\newcommand*\bigcdot{\mathpalette\bigcdot@{1.5}}
\newcommand*\bigcdot@[2]{\mathbin{\vcenter{\hbox{\scalebox{#2}{$\m@th#1\cdot$}}}}}
\makeatother

\newcounter{excounter}[section]

\newcounter{rmcounter}

\newcounter{dfcounter}

\newcounter{thmcounter}

\newcounter{corcounter}[thmcounter]

\newcounter{prcounter}

\newcounter{clcounter}

\usepackage{amsthm}

\theoremstyle{plain}
\newtheorem{theorem}{Theorem}
\newtheorem{lemma}[theorem]{Lemma}

\newtheorem{corollary}[theorem]{Corollary}
\newtheorem{tflexample}{Example}

\newtheorem{assumption}{Assumption}
\newtheorem{problem}{Problem}
\newtheorem{remark}{Remark}

\newcommand{\TFLstatementend}[2]{%
  \AddToHook{env/#1/begin}{%
    \renewcommand{\qedsymbol}{\ensuremath{#2}}%
    \pushQED{\qed}%
  }%
  \AddToHook{env/#1/end}{\popQED}%
}

\TFLstatementend{theorem}{\vartriangle}
\TFLstatementend{lemma}{\vartriangle}
\TFLstatementend{proposition}{\vartriangle}
\TFLstatementend{corollary}{\vartriangle}
\TFLstatementend{assumption}{\diamond}
\TFLstatementend{problem}{\diamond}
\TFLstatementend{remark}{\blacklozenge}
\TFLstatementend{definition}{\bullet}
\TFLstatementend{tflexample}{\triangleleft}

\renewcommand{\qedsymbol}{\ensuremath{\blacksquare}}

\allowdisplaybreaks[2]
\newcommand{\dist}{\operatorname{dist}}
\newcommand{\abs}[1]{\lvert#1\rvert}

\makeatletter
\let\NAT@parse\undefined
\makeatother

\usepackage[
    colorlinks=true,
    linkcolor=blue,
    citecolor=blue,
    urlcolor=blue,
    breaklinks=true,
    bookmarks=true,
    bookmarksopen=true
]{hyperref}

\title{Multirate Observer-Based Transverse Feedback Linearization for Quadrotor Path Following}
\author{Maryam Mahmood$^{1}$, Adeel Akhtar$^{2}$, and Usman Ali$^{3}$%
\thanks{$^{1}$Maryam Mahmood is with the School of Electrical Engineering \& Computer Science, National University of Sciences \& Technology, Islamabad, Pakistan.
\texttt{mmahmood.msee23seecs@seecs.edu.pk}}%
\thanks{$^{2}$Adeel Akhtar is with the Department of Mechanical \& Industrial Engineering, New Jersey Institute of Technology, Newark, NJ 07102, USA.
\texttt{adeel.akhtar@njit.edu}}%
\thanks{$^{3}$Usman Ali is with the School of Engineering, Infrastructure and Sustainable Development, De Montfort University, Leicester, LE1 9BH, UK.
\texttt{usman.ali@dmu.ac.uk}}%
}
\makeatletter\let\oldmaketitle\@maketitle
\renewcommand{\@maketitle}{\oldmaketitle\begin{center}\includegraphics[width=0.95\textwidth]{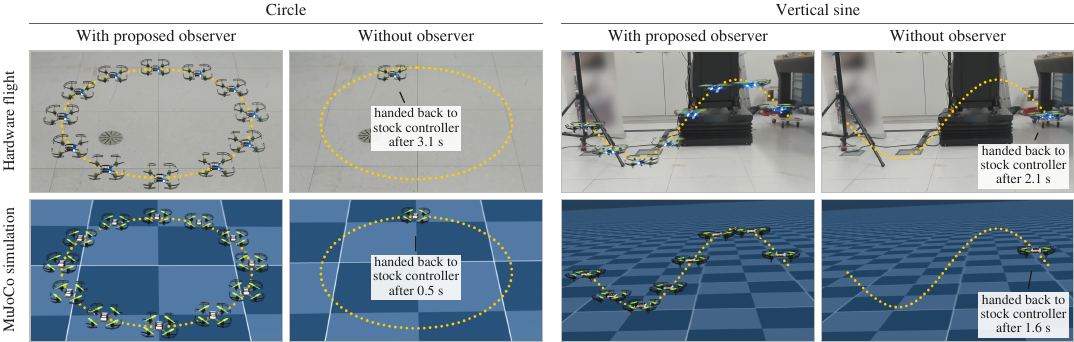}\end{center}%
\setcounter{figure}{0}\refstepcounter{figure}\label{fig:hw-photo}{\footnotesize Fig.~\thefigure.\quad TFL with and without the proposed observer in flight experiments (top) and MuJoCo simulations (bottom). Yellow dots indicate the prescribed path. In the flights shown without the observer, the firmware returned control to the stock controller when a safety limit was reached (Section~\ref{sec:hw}).\par}}\makeatother
\begin{document}
\maketitle

\begin{abstract}
Dynamically extended transverse feedback linearization (TFL) addresses the coupled translational and rotational dynamics of quadrotors through a single nonlinear feedback law. Its onboard implementation is particularly challenging when position measurements are available at a considerably lower rate than that required for feedback. In this paper, we exploit the structure of the translational dynamics to design a lightweight six-state observer that reconstructs position and velocity between successive position measurements using the available thrust and attitude information. We derive explicit observer gains and establish sufficient conditions for exponential convergence of the nominal estimation error under time-varying measurement intervals. For constant-speed progression, we establish nominal invariance and local uniform exponential attraction of the augmented path-following manifold under suitable conditions. We also derive intersample estimation-error bounds and an ultimate bound on the distance from the prescribed path under measurement noise and plant disturbances. The transverse guarantees extend to alternative progression laws. We demonstrate the proposed approach through firmware-in-the-loop simulations and flight experiments on a Crazyflie~2.1 Brushless. We implement the coupled TFL law onboard without a separate attitude controller. In the circular flights with moving-target regulation and faster closed-loop poles, the quadrotor completed each maneuver using the observer. With the same lead compensation, feedback using held measurements triggered a safety hand-back in each flight. Open-source code and detailed results are available at \url{https://gradslab.github.io/multirate-tfl/}.
\end{abstract}
\vspace{0pt plus 32pt}

\section{Introduction}\label{sec:intro}

A fundamental objective in mobile robotics is to steer a robot from one location to another along a prescribed path or trajectory. While trajectory tracking requires the robot to follow a time-parametrized reference, geometric path following separates the spatial objective of remaining on the path from the temporal objective of progressing along it~\cite{akhtar2015dynamic}. Such flexibility is particularly desirable in applications such as aerial inspection, where spatial accuracy takes precedence over the timing of the motion. Transverse feedback linearization (TFL)~\cite{akhtar2012,NieConMagTos2008,roza2012path} provides a systematic nonlinear control framework for geometric path following by decomposing the nominal closed-loop dynamics into transverse and tangential subsystems. This decomposition enables the independent design of path stabilization and progression control laws and, under appropriate conditions, guarantees nominal invariance and local exponential attraction of the path-following manifold~\cite{akhtar2022coordinated,lawati2026}. These properties are especially important in safety-critical applications~\cite{tariq2026decentralized,tariq2026dual}. However, realizing these geometric control properties on miniature quadrotors under practical sensing and computational constraints remains a significant challenge. This paper addresses this challenge both theoretically and experimentally.

TFL-based path-following controllers have been experimentally demonstrated on ground robots~\cite{akhtar2015dynamic} and robotic manipulators~\cite{hladio2011experiments}.
For individual quadrotors, TFL and related set-stabilization techniques have been developed using dynamic extension of the thrust~\cite{akhtar2012,roza2012path} and, more recently, quasi-static feedback~\cite{lawati2026}. Other developments include coordinated and collision-free path following of multiple aerial vehicles~\cite{akhtar2022coordinated,tariq2026decentralized}, fault-tolerant and attack-resilient path following~\cite{allawati2026quasistatic,mahmood2025pathinvariance}, and constrained path following of aerial manipulators~\cite{tariq2026dual}.
Several of these developments have been evaluated primarily through simulations.

Experimental demonstrations of TFL have also been reported in aerial robotics~\cite{akhtar2023payload,kumar2017path}. For instance, the authors of~\cite{kumar2017path} implemented TFL within a cascaded control architecture, relying on sufficiently fast inner control loops to approximate the translational dynamics of the quadrotor by a double integrator.
Dynamically extended TFL~\cite{akhtar2012} addresses the coupled translational and rotational dynamics through a single nonlinear feedback law that computes the thrust-extension input and body torques. Without a separate attitude control loop, this implementation requires full-state information at the control rate.

On a miniature quadrotor, attitude estimates and angular velocity measurements are typically available at a considerably higher rate than position measurements from vision or GNSS. Furthermore, translational velocity is often not measured directly.
Evaluating the feedback law only upon receipt of a position measurement limits the rate at which the rotational dynamics can be controlled.
Alternatively, evaluating the feedback law at a higher rate while holding the latest position and velocity estimates constant introduces errors as the quadrotor moves between successive measurements.
Although sampled-data and multirate implementations of TFL have been investigated in~\cite{elobaid2020digital,elobaid2021carlike}, preserving the geometric stability properties of dynamically extended TFL under intermittent partial-state measurements remains an important challenge.

State estimation offers a natural means of reconstructing the missing translational states between successive position measurements. A variety of estimation techniques have been investigated in the literature, including extended~\cite{mueller2015fusing}, invariant~\cite{barrau2017invariant}, and unscented~\cite{loianno2016visual} Kalman filters, as well as hybrid observers for intermittent measurements~\cite{ferrante2016,wang2020} and high-gain observers for sampled outputs~\cite{hernandez2019,hernandez2026}.
For the onboard realization of dynamically extended TFL, we exploit the fact that the nominal translational acceleration of the quadrotor is determined by its thrust and attitude. We use this acceleration to predict the position and velocity between successive position measurements and correct both estimates upon receipt of a new measurement. This structure permits a simple, lightweight observer dedicated to the six translational states, with low computational overhead, explicit correction gains and analytically verifiable convergence conditions. For a fixed measurement interval, the observer has the prediction-correction structure of an $\alpha$-$\beta$ tracker~\cite{kalata1984}, with the nominal acceleration obtained from the thrust and attitude.

The availability of a convergent state estimator, however, does not automatically guarantee the preservation of the nominal geometric properties of TFL when the feedback law is evaluated at the estimated state.
Indeed, even under nominal conditions, an initial estimation error can introduce a perturbation in the transverse dynamics and cause the quadrotor to depart from the prescribed path.
Although separation principles have been established for linear systems with sporadic measurements~\cite{ferrante2015observerbased} and, locally, for nonlinear systems with continuous output measurements~\cite{teel2010separation}, these results do not directly address the observer-based realization of dynamically extended TFL under multirate sensing. For quadrotors, observer-based controllers have been developed for path following~\cite{mendoza2019} and trajectory tracking~\cite{akbar2016,boss2020,lefeber2020,tian2023}. In particular, Tian et al.~\cite{tian2023} address intermittent output measurements through a backstepping design that treats the translational and rotational subsystems separately, while Kim et al.~\cite{kim2026} combine dynamic extension with an extended-state observer under continuous position measurements. More generally, path following under intermittent state feedback has been investigated in~\cite{chen2019}, and TFL under partial-state information has been studied for single-input systems in~\cite{nielsen2014}.
To the best of our knowledge, nominal invariance and local exponential attraction of the augmented path-following manifold have not been established for dynamically extended quadrotor TFL with intermittent position measurements and observer-based translational feedback.

\begin{figure}[!tb]
\centering
\includegraphics[width=0.95\columnwidth]{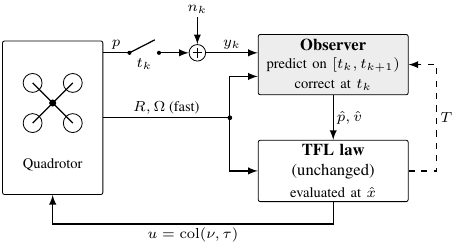}
\caption{Observer--TFL interconnection. The observer predicts position and velocity using $T$ and $R_3$ and corrects both estimates using $y_k$. The TFL law is evaluated at $\hat x$.}
\label{fig:overview}
\end{figure}

In this work, we aim to bridge the gap between the theoretical development of dynamically extended TFL and its practical realization on miniature quadrotors under multirate sensing. To this end, we propose a six-state prediction-correction observer that uses fixed gains and requires no online covariance propagation. We retain the dynamically extended TFL law of~\cite{akhtar2012} and evaluate it using the reconstructed translational states, as illustrated in Fig.~\ref{fig:overview}.

A key observation underlying our design is that the observer and the quadrotor share the same nominal translational acceleration. Consequently, the corresponding terms cancel in the estimation-error dynamics, yielding a linear nominal error system independent of the nonlinear feedback law. We exploit this property to explicitly select the observer gains and establish exponential convergence under suitable bounds on the time-varying measurement intervals. Next, we establish conditions under which the resulting observer-controller interconnection preserves the fundamental geometric properties of TFL, namely, nominal invariance and local exponential attraction of the augmented path-following manifold. We also derive practical error bounds under measurement noise and plant disturbances. Finally, we demonstrate the proposed approach through physics-based simulations and its onboard implementation on a miniature quadrotor without relying on a separate attitude stabilization loop during path-following operation.

The main contributions of this work are as follows:
\begin{enumerate}
    \item
    A six-state observer with explicit fixed gains, an endpoint contraction test for time-varying measurement intervals and intersample estimation-error bounds (Lemmas~\ref{lem:gains} and~\ref{lem:observer}).

    \item
    Conditions for nominal invariance and local uniform exponential attraction of the augmented path-following manifold, together with ultimate path-error bounds under measurement noise and plant disturbances (Theorem~\ref{thm:closed-loop} and Corollary~\ref{cor:contain}). The transverse guarantees extend to alternative progression laws (Corollary~\ref{cor:progression}).

    \item
    Firmware-in-the-loop comparisons with finite-dif\-fer\-ence velocity estimation and a Kalman predictor, including investigations of measurement noise and controller update rate.

    \item
    Onboard implementation of the fully coupled observer-based TFL controller without a separate attitude controller. Flight experiments investigate path accuracy, recovery from initial displacements and operation with faster nominal poles.
\end{enumerate}

The remainder of this paper is organized as follows. In Section~\ref{sec:model}, we introduce the quadrotor model and multirate measurements, recall the nominal TFL controller and formulate the path-following problem. In Section~\ref{sec:observer}, we design and analyze the multirate observer. We establish the closed-loop path-following properties in Section~\ref{sec:stability} and present the simulations and flight experiments in Section~\ref{sec:simulations}. We conclude in Section~\ref{sec:conclusion}. The proofs of the main results are collected in the Appendix.

\emph{Notation.} We use $\norm{\cdot}$ or $\norm{\cdot}_2$ for the Euclidean norm and $\norm{\cdot}_2$ for the induced matrix norm. For $P=P^\top\succ0$, $\norm z_P=(z^\top Pz)^{1/2}$ and $\norm A_{P\to P}=\norm{P^{1/2}AP^{-1/2}}_2$. We write $DF$ and $D_pF$ for the full and partial Jacobians, and $L_b a=Da\,b$ for the Lie derivative, with $L_b^0a=a$. We write \(\operatorname{dist}(x,S)=\inf_{y\in S}\norm{x-y}_2\) and \(\operatorname{dist}(V,S)=\inf_{x\in V}\operatorname{dist}(x,S)\).

\section{\texorpdfstring{Quadrotor Model and Problem Formulation}{Quadrotor Model and Problem Formulation}}\label{sec:model}

\subsection{\texorpdfstring{Quadrotor Dynamics and Thrust Extension}{Quadrotor Dynamics and Thrust Extension}}\label{sec:quadmodel}
Let $p,v\in\R^3$ denote position and velocity in the navigation frame $\mathscr N$, with $e_3=\col{0,0,1}$ pointing along gravity. The rotation $R\in\SO(3)$ maps the body frame $\mathscr B$ to $\mathscr N$, and $\Omega$ denotes the body angular velocity. Following~\cite{lawati2026}, we use $2$-$1$-$3$ Euler angles $\eta=\col{\theta,\phi,\psi}$. With $s_\alpha,c_\alpha,t_\alpha$ denoting sine, cosine and tangent, respectively, and $c_\phi\ne0$,
\[
\begin{aligned}
R_3=Re_3&=\col{s_\theta c_\phi,-s_\phi,c_\theta c_\phi},\\
\dot\psi&=t_\phi(s_\psi\Omega_1+c_\psi\Omega_2)+\Omega_3.
\end{aligned}
\]
For mass $m>0$, inertia $J=J^\top\succ0$, thrust $T>0$ and body torque $\tau$, the nominal equations are~\cite{akhtar2012,lawati2026}
\begin{subequations}\label{eq:plant}
\begin{align}
\dot p&=v,& \dot v&=\g e_3-\frac{T}{m}R_3,\label{eq:plant-p}\\
\dot R&=R[\Omega]_\times,&
J\dot\Omega&=\tau-\Omega\times J\Omega.\label{eq:plant-R}
\end{align}
\end{subequations}
Here $\g>0$ is the gravitational acceleration and $[a]_\times b=a\times b$. Following~\cite{akhtar2012}, we introduce two integrators at the thrust input,
\begin{equation}\label{eq:extension}
\dot T=S,\qquad\dot S=\nu.
\end{equation}
The extended state and input are
\[
x=\col{p,v,\eta,\Omega,T,S}\in\cX\subset\R^{14},\quad
u=\col{\nu,\tau}\in\R^4.
\]
The software states $T,S$ do not imply perfect realization of thrust or thrust rate by the motors. Writing the nominal dynamics as $\dot x=f(x)+G(x)u$, with $G=[g_1,\ldots,g_4]$, we model discrepancies by
\begin{equation}\label{eq:distplant}
\dot x=f(x)+G(x)\bigl(u_c+\delta u\bigr)+E_vd(t).
\end{equation}
Here $u_c$ is the commanded input, $\delta u=\col{\delta\nu,\delta\tau}$ is the input mismatch and $E_v=\col{0_{3\times3},I_3,0_{8\times3}}$ injects the acceleration mismatch $d$ into $\dot v$. For instance, an aerodynamic force $F_d$ in $\mathscr N$ and actual collective thrust $T_a$ give
\begin{equation}\label{eq:force-mismatch}
d=\frac{F_d}{m}-\frac{T_a-T}{m}R_3.
\end{equation}
An exact software extension gives $\delta\nu=0$. We account for thrust mismatch through $d$ without prescribing motor dynamics.

\subsection{\texorpdfstring{Multirate Measurements}{Multirate Measurements}}\label{sec:info}
Position measurements arrive at times $t_k$ according to
\begin{equation}\label{eq:meas}
y_k=p(t_k)+n_k,
\end{equation}
where $n_k\in\R^3$ denotes noise and $\Delta_k=t_{k+1}-t_k$ may vary. Velocity is not measured directly. Attitude and body rates are available at a higher rate, while $T,S$ are internal to the controller.

In the analysis, $R$ and $\Omega$ are continuously available without error. The observer and controller use the same nominal thrust and operate continuously between measurements. The observer corrects its estimates only when a new position arrives. We do not explicitly model digital integration or control discretization errors. Under nominal conditions $d=0$ and $\delta u=0$ almost everywhere and $n_k=0$ for all $k$.

We seek to reconstruct position and velocity while preserving the path-following properties of the nominal full-state controller. To make this objective precise, we recall the TFL construction of~\cite{akhtar2012}.

\subsection{\texorpdfstring{Nominal Transverse Feedback Linearization}{Nominal Transverse Feedback Linearization}}\label{sec:tfl}

Let $\cC\subset\R^3$ be an oriented, smooth, compact embedded curve described on a tubular neighborhood $\cU_p$ by smooth functions $h_1,h_2:\cU_p\to\R$ satisfying
\begin{equation}\label{eq:path}
\begin{aligned}
\cC&=\{p\in\cU_p:h_1(p)=h_2(p)=0\},\\
\nabla_p h_1(p)\times\nabla_p h_2(p)&\ne0,\quad p\in\cU_p.
\end{aligned}
\end{equation}
The column gradients are thus independent. Let $\pi_s$ be a local arc-length coordinate extended smoothly off the path. On a closed curve we continue the phase modulo the path length through compatible charts. For constant progression speed $v_d\ge0$ and yaw $\psi_d$, select the outputs
\[
H=\col{h_1(p),h_2(p),\pi_s(p),\psi-\psi_d}.
\]
On an open set $\cU\subset\cX$ with $T>0$, $c_\phi\ne0$ and $\rank D_p\col{h_1,h_2,\pi_s}=3$, the vector relative degree is $(r_1,r_2,r_3,r_4)=(4,4,4,2)$ under the conditions of~\cite[Lemma~5.1]{akhtar2012}. In particular, $L_{g_j}L_f^kH_i=0$ for $0\le k\le r_i-2$ and all $i,j$. For $i=1,2$, define the transverse coordinates
\begin{equation}\label{eq:transverse}
\begin{aligned}
\xi_i&=\col{h_i,L_fh_i,L_f^2h_i,L_f^3h_i},\\
\xi_\perp&=\col{\xi_1,\xi_2}\in\R^8.
\end{aligned}
\end{equation}
The progression and yaw coordinates complete the transformation
\[
\begin{aligned}
\zeta_s&=\col{\pi_s,L_f\pi_s,L_f^2\pi_s,L_f^3\pi_s},\\
\zeta_\psi&=\col{\psi-\psi_d,L_f(\psi-\psi_d)},\\
\cT(x)&=\col{\xi_\perp,\zeta_s,\zeta_\psi}\in\R^{14}.
\end{aligned}
\]
Since $\sum_i r_i=14$, $\cT$ is a local diffeomorphism with no internal dynamics~\cite[Corollary~5.2]{akhtar2012}. Define the decoupling matrix $\cD$ and drift vector $b_T$ by
\begin{equation}\label{eq:decoupling}
\cD_{ij}=L_{g_j}L_f^{r_i-1}H_i,\qquad
(b_T)_i=L_f^{r_i}H_i.
\end{equation}
The input first appears in $H_i^{(r_i)}=(b_T)_i+\sum_{j=1}^4\cD_{ij}u_j$. Since $\cD$ is nonsingular, we may assign the four virtual inputs $H_i^{(r_i)}=w_i$ independently, with $w=\col{w_1,w_2,w_s,w_\psi}$ and $w_3=w_s$, $w_4=w_\psi$. For each transverse chain, $i=1,2$, choose $w_i=-K_i\xi_i$ so that $A_4-B_4K_i$ is Hurwitz, where $(A_4,B_4)$ is the standard chain of four integrators with $B_4=\col{0,0,0,1}$. For progression and yaw, select
\begin{align*}
w_s&=-k_{s1}(L_f\pi_s-v_d)-k_{s2}L_f^2\pi_s-k_{s3}L_f^3\pi_s,\\
w_\psi&=-k_{\psi1}(\psi-\psi_d)-k_{\psi2}L_f(\psi-\psi_d),
\end{align*}
where the gains are chosen such that the polynomials $s^3+k_{s3}s^2+k_{s2}s+k_{s1}$ and $s^2+k_{\psi2}s+k_{\psi1}$ are Hurwitz. The resulting nominal full-state feedback law is therefore given by
\begin{equation}\label{eq:kappa}
\kappa(x)=\cD(x)^{-1}
\left(\col{-K_1\xi_1,-K_2\xi_2,w_s,w_\psi}-b_T(x)\right).
\end{equation}
The progression law regulates the derivative of $\pi_s$ and leaves the phase itself free.

\subsection{\texorpdfstring{Path-Following Manifold and Nominal Stability}{Path-Following Manifold and Nominal Stability}}\label{sec:manifold}
Let the progression-speed and yaw errors be
\[
\begin{aligned}
\eta_s&=\col{L_f\pi_s-v_d,L_f^2\pi_s,L_f^3\pi_s},\\
\eta_\psi&=\col{\psi-\psi_d,L_f(\psi-\psi_d)}.
\end{aligned}
\]
Thus thirteen of the fourteen coordinates are regulated. Collecting them gives
\begin{equation}\label{eq:normal}
 z_N=\cN(x)=\col{\xi_\perp,\eta_s,\eta_\psi}\in\R^{13}.
\end{equation}
The nominal path-following manifold is $\cX^\star=\{x\in\cU:\cN(x)=0\}$. Under full-state feedback $u=\kappa(x)$, the nominal normal dynamics satisfy
\begin{equation}\label{eq:AN}
\dot z_N=A_N z_N.
\end{equation}
Here $A_N=\operatorname{blkdiag}(A_4-B_4K_1,A_4-B_4K_2,A_s,A_\psi)$, where $A_s,A_\psi$ are the companion matrices of the progression-speed and yaw polynomials with a unit superdiagonal and last rows $-\col{k_{s1},k_{s2},k_{s3}}^\top$ and $-\col{k_{\psi1},k_{\psi2}}^\top$, respectively. All four blocks are Hurwitz. Thus $\cX^\star$ is invariant and $z_N$ decays exponentially as long as $x$ remains in $\cU$. Since $\dot\pi_s=v_d+\eta_{s,1}$, where $\eta_{s,1}$ is the first component of $\eta_s$, the quadrotor progresses along $\cC$ at speed $v_d$ with yaw $\psi_d$ on $\cX^\star$.

\begin{remark}
The condition $p\in\cC$, even when the velocity is tangent to $\cC$, is insufficient to ensure that $x\in\cX^\star$. For instance, a quadrotor moving tangentially along a horizontal circle will depart from the circle if its thrust does not provide the required centripetal acceleration. The additional conditions defining $\cX^\star$ account for the higher-order dynamics of the quadrotor.
\end{remark}

To recover these properties under multirate sensing, we evaluate the same feedback law using estimates of the translational states.

\subsection{\texorpdfstring{Multirate Output-Feedback Path Following}{Multirate Output-Feedback Path Following}}\label{sec:problem}

Let $z=\col{p,v}$ and $\hat z=\col{\hat p,\hat v}$ denote the translational state and its estimate. We define $e=\hat z-z=\col{\hat p-p,\hat v-v}=\col{e_p,e_v}$. The commanded input is
\[
u_c=\kappa(\hat x),\qquad \hat x=\col{\hat p,\hat v,\eta,\Omega,T,S}.
\]
The corresponding augmented path-following manifold is
\begin{equation}\label{eq:Mstar}
\cM^\star=\{(x,\hat z):x\in\cX^\star,\ \hat z=\col{p,v}\}.
\end{equation}
Thus both the normal and estimation errors must vanish on $\cM^\star$. We first consider constant speed and yaw. Corollary~\ref{cor:progression} addresses other progression laws.

\begin{assumption}[Regularity and feasibility]\label{ass:regularity}
\emph{(i) Regularity.} Let $\cK_+\Subset\cU$ be a compact operating region. Throughout $\cU$, the nominal thrust satisfies $T\ge T_{\min}>0$, the attitude parameterization and path-phase charts are regular, $\cT$ is a local diffeomorphism and $\cD$ is nonsingular.

\emph{(ii) Feasibility of the prescribed motion.} For the prescribed path, constant progression speed and yaw, $\cX^\star$ is nonempty and lies in the interior of $\cK_+$. The inputs prescribed by $\kappa$ are feasible throughout $\cK_+$.
\end{assumption}
In particular, $D\kappa$ is bounded on $\cK_+$. Regularity requires $c_\phi\ne0$ and, for the angular phase of a horizontal circle centered at the origin, $p_1^2+p_2^2\ne0$ with compatible charts along the path. The local regularity conditions for the extended quadrotor are given in~\cite{akhtar2012}.

\begin{assumption}[Measurements and disturbances]\label{ass:bounds}
The measurement intervals $\Delta_k$ introduced in Section~\ref{sec:info} and the measurement noise $n_k$ satisfy
\[
0<\Delta_{\min}\le\Delta_k\le\Delta_{\max},\qquad \norm{n_k}\le\bar n,
\]
for all $k$.

The observer and the plant model use the same nominal thrust-direction vector $R_3$ and thrust $T$. The disturbances $d$ and $\delta u$ in~\eqref{eq:distplant} are Lebesgue measurable and satisfy
\[
\norm{d(t)}\le\bar d,\qquad
\norm{\delta u(t)}_{R_u}\le\bar u
\]
almost everywhere, where $R_u\succ0$ is a fixed positive diagonal weight accounting for the different physical units and magnitudes of the input mismatch components.
\end{assumption}

We can now state the multirate path-following problem.

\begin{problem}[Multirate output-feedback path following]\label{prob:main}
Consider the dynamically extended quadrotor~\eqref{eq:distplant}, the prescribed path $\cC$ in~\eqref{eq:path}, and the nominal TFL law~\eqref{eq:kappa}. Under Assumptions~\ref{ass:regularity} and~\ref{ass:bounds}, design a translational observer using the intermittent position measurements~\eqref{eq:meas} and the available attitude and nominal thrust information. Determine sufficient conditions on the observer gains and measurement intervals under which the feedback $u_c=\kappa(\hat x)$ achieves the following objectives for all admissible measurement sequences.
\begin{enumerate}
    \renewcommand{\labelenumi}{\textbf{G\arabic{enumi}}}
    \renewcommand{\theenumi}{G\arabic{enumi}}

    \item \label{goal:1} \textit{Nominal invariance.} Under nominal conditions, the augmented path-following manifold $\cM^\star$ is invariant during both continuous evolution and measurement corrections.

    \item \label{goal:2} \textit{Nominal exponential attraction.} Under nominal conditions, the regulated normal state $z_N$ and the estimation error $e$ converge locally and uniformly exponentially to zero, while the phase along the prescribed path remains free.

    \item \label{goal:3} \textit{Practical error bounds.} In the presence of bounded measurement noise and plant disturbances, establish explicit bounds on $z_N$ and $e$, both at and between successive measurement instants, and determine an ultimate bound on the distance of the quadrotor from the prescribed path.

\end{enumerate}

\end{problem}

These objectives are local. The sensitivity estimate requires the segment $[x,\hat x]$ to lie in $\cK_+$. For a compact feasible manifold, Corollary~\ref{cor:contain} gives conditions on the initial errors and disturbance bounds that ensure this for all time.

\section{\texorpdfstring{Multirate Observer Design and Analysis}{Multirate Observer Design and Analysis}}\label{sec:observer}
By~\eqref{eq:plant-p}, thrust and attitude determine the nominal translational acceleration. Both are available between position measurements, allowing us to reconstruct position and velocity without estimating the rotational states.

\subsection{\texorpdfstring{Observer construction and estimation-error dynamics}{Observer construction and estimation-error dynamics}}\label{sec:observer-design}
Between successive position measurements, we propagate the position and velocity estimates for $t\in[t_k,t_{k+1})$ according to
\begin{equation}\label{eq:observer-flow}
\dot{\hat p}=\hat v,\qquad
\dot{\hat v}=\g e_3-\frac{T(t)}mR_3(t).
\end{equation}
The predictor~\eqref{eq:observer-flow} does not require measurements of the translational acceleration. Superscripts $-$ and $+$ denote pre- and post-correction values, respectively. Upon receiving a new position measurement $y_k$, we compute the innovation $\varepsilon_k=y_k-\hat p(t_k^-)$ and correct both estimates as follows.
\begin{equation}\label{eq:observer-jump}
\hat p(t_k^+)=\hat p(t_k^-)+k_p\varepsilon_k,\quad
\hat v(t_k^+)=\hat v(t_k^-)+k_v\varepsilon_k,
\end{equation}
where $k_p$ and $k_v$ are the position and velocity correction gains, respectively. As illustrated in Fig.~\ref{fig:overview}, we use the resulting estimates $\hat p$ and $\hat v$ to evaluate the existing TFL law~\eqref{eq:kappa} without redesigning the controller.

For a fixed measurement interval $\Delta_p$, the observer has the prediction-correction structure of an $\alpha$-$\beta$ tracker~\cite{kalata1984}, with $\alpha=k_p$ and $\beta=k_v\Delta_p$. It requires neither finite-difference velocity estimates nor covariance updates. 

The plant and predictor share the nominal acceleration $\g e_3-(T/m)R_3$. These terms cancel on subtracting the plant dynamics from the predictor, leaving $\dot e_v=-d(t)$. Since $\varepsilon_k=-e_p(t_k^-)+n_k$, the estimation error satisfies
\begin{subequations}\label{eq:error}
\begin{align}
\dot e_p&=e_v,&\dot e_v&=-d(t),\label{eq:error-flow}\\
e(t_k^+)&=J_ee(t_k^-)+K_en_k,\label{eq:error-jump}
\end{align}
\end{subequations}
where
\[
J_e=\begin{bmatrix}(1-k_p)I_3&0\\-k_vI_3&I_3\end{bmatrix},\quad
K_e=\begin{bmatrix}k_pI_3\\k_vI_3\end{bmatrix}.
\]
The homogeneous error dynamics are thus linear and independent of the TFL law. The input mismatch $\delta u$ does not enter explicitly, although a persistent acceleration mismatch may bias the estimates. Writing $\dot e=A_ee-E_6d$ between corrections, we have
\[
A_e=\begin{bmatrix}0&I_3\\0&0\end{bmatrix},\qquad
E_6=\begin{bmatrix}0_{3\times3}\\I_3\end{bmatrix}.
\]

\subsection{\texorpdfstring{Observer Gain Selection and Variable Measurement Intervals}{Observer Gain Selection and Variable Measurement Intervals}}\label{sec:jitter}
Since $A_e^2=0$, the transition matrix is $\Phi_e(h)=I_6+hA_e$. Over a prediction interval of length $h\in[0,\Delta_k]$, the acceleration mismatch contributes
\[
w_k(h)=-\int_0^h\Phi_e(h-s)E_6d(t_k+s)\,ds.
\]
Propagating the error and correcting at the next measurement gives
\begin{equation}\label{eq:disturbed-interval}
\begin{aligned}
e(t_{k+1}^+)={}&M_e(\Delta_k)e(t_k^+)\\
 &+J_ew_k(\Delta_k)+K_en_{k+1},
\end{aligned}
\end{equation}
where $M_e(\Delta)=J_e\Phi_e(\Delta)=M_2(\Delta)\otimes I_3$ and
\[
M_2(\Delta)=\begin{bmatrix}1-k_p&(1-k_p)\Delta\\-k_v&1-k_v\Delta\end{bmatrix}.
\]
The three axes have identical error dynamics. Without noise or acceleration mismatch, the post-correction error evolves through products of $M_e(\Delta_k)$. We first select the gains for a nominal interval $\Delta_p$. Since Schur stability of each factor does not guarantee stability under switching, we seek a common contraction for variable intervals.

\begin{lemma}[Observer gains and uniform contraction]\label{lem:gains}
\emph{(i)} For periodic measurements with $\Delta_k=\Delta_p>0$, let $q\in(0,1)$ and choose
\begin{equation}\label{eq:gains}
k_p=1-q^2,\qquad k_v=\frac{(1-q)^2}{\Delta_p}.
\end{equation}
Then $M_e(\Delta_p)$ is Schur stable, with all six eigenvalues equal to $q$.

\emph{(ii)} For any fixed gains, let $M_-=M_e(\Delta_{\min})$ and $M_+=M_e(\Delta_{\max})$. Given $P=P^\top\succ0$ and $0<\rho_o<1$, the inequality
\begin{equation}\label{eq:contraction}
M_e(\Delta)^\top PM_e(\Delta)\preceq\rho_o^2P
\end{equation}
holds for every $\Delta\in[\Delta_{\min},\Delta_{\max}]$ if and only if
\begin{equation}\label{eq:endpoints}
M_-^\top PM_-\preceq\rho_o^2P,\qquad
M_+^\top PM_+\preceq\rho_o^2P.
\end{equation}
\end{lemma}

\begin{remark}
For periodic measurements, $q$ determines the asymptotic decay per correction. Since $N=M_2(\Delta_p)-qI_2\ne0$ and $N^2=0$ by the Cayley--Hamilton theorem, $M_2(\Delta_p)^k=q^kI_2+kq^{k-1}N$ for $k\ge1$. Decreasing $q$ gives faster asymptotic convergence but increases both correction gains and hence the direct contribution of measurement noise.
\end{remark}

The periodic design admits a strict quadratic Lyapunov inequality at $\Delta_p$ and, by continuity, for sufficiently small variations about $\Delta_p$. For a prescribed range, we check both endpoints with the same $P$ and $\rho_o$. The weight $P$ accounts for the different units of position and velocity.

\begin{tflexample}
At the $30$~Hz simulation rate, $\Delta_p=1/30$~s and $q=0.8$ give $k_p=0.36$ and $k_v=1.2$~s$^{-1}$. For $\Delta_p\pm3$~ms, choose $P=P_2\otimes I_3$, with
\[
P_2\simeq\begin{bmatrix}1946.3649&-349.2273\\-349.2273&147.7228\end{bmatrix}.
\]
The induced $P$-norms at the lower and upper endpoints are $0.9480$ and $0.9368$, respectively. Thus $\rho_o=0.95$ suffices throughout the interval.
\end{tflexample}

The endpoint test is exact for the common quadratic condition~\eqref{eq:contraction}. Failure to find such a certificate does not imply instability of the observer.

\subsection{\texorpdfstring{Intersample error bounds and exponential convergence}{Intersample error bounds and exponential convergence}}\label{sec:intersample}
To bound the estimation error between corrections, let

\begin{equation}\label{eq:observer-constants}
\begin{aligned}
\Gamma&=\max_{0\le t\le \Delta_{\max}}\norm{\Phi_e(t)}_{P\to P},\\
J_P&=\norm{J_e}_{P\to P},\quad
N_P=\norm{P^{1/2}K_e}_2,\\
D_o&=\Gamma \Delta_{\max}\norm{P^{1/2}E_6}_2\,\bar d,\\
\delta_o&=J_PD_o+N_P\bar n.
\end{aligned}
\end{equation}

During prediction, $\Gamma$ bounds the amplification of the initial error and $D_o$ the contribution of the acceleration mismatch. At correction, $\delta_o$ accounts for both this mismatch and measurement noise.

Let $t_{k_0}$ denote the initial measurement instant, and define
\[
\begin{aligned}
E_k&=\norm{e(t_k^+)}_P,\qquad H_e=\Gamma\frac{\delta_o}{1-\rho_o}+D_o,\\
C_e&=\frac{\Gamma}{\rho_o},\qquad \lambda_e=-\frac{\ln\rho_o}{\Delta_{\max}}>0.
\end{aligned}
\]

\begin{lemma}[Multirate observer error bounds]\label{lem:observer}
Consider~\eqref{eq:error} under Assumption~\ref{ass:bounds}. Let the observer gains satisfy~\eqref{eq:endpoints} for a common $P=P^\top\succ0$ and $\rho_o\in(0,1)$. Then, for every admissible measurement sequence and $k\ge k_0$, the following hold.

(i) The post-correction estimation error satisfies
\begin{subequations}\label{eq:observer-estimate}
\begin{align}
E_{k+1}&\le\rho_oE_k+\delta_o,\label{eq:observer-camera}\\
E_k&\le\rho_o^{k-k_0}E_{k_0}+(1-\rho_o^{k-k_0})\frac{\delta_o}{1-\rho_o}.
\end{align}
(ii) Between successive measurements,
\begin{equation}
\norm{e(t)}_P\le\Gamma E_k+D_o,\qquad
 t\in[t_k,t_{k+1}).\label{eq:observer-between}
\end{equation}
\end{subequations}
In particular, if the disturbance and measurement bounds hold for all time, then
\begin{equation}\label{eq:He}
\limsup_{t\to\infty}\norm{e(t)}_P\le
H_e.
\end{equation}
(iii) In the absence of acceleration mismatch and measurement noise,
\begin{equation}\label{eq:observer-exp}
\norm{e(t)}_P\le C_e e^{-\lambda_e(t-t_{k_0})}E_{k_0},\qquad t\ge t_{k_0}.
\end{equation}
\end{lemma}

The post-correction error decreases strictly whenever $E_k>\delta_o/(1-\rho_o)$. We next examine how the estimation error affects the physical path-following dynamics.

\section{Observer-TFL Closed-Loop Stability Analysis}\label{sec:stability}
We examine how estimation errors and plant disturbances affect the normal dynamics and establish conditions under which the quadrotor remains in the region where the TFL law is well defined.

\subsection{\texorpdfstring{Perturbed normal dynamics}{Perturbed normal dynamics}}\label{sec:sensitivity}
Since we reconstruct only the translational states, the feedback state satisfies
\begin{equation}\label{eq:feedback-state}
\hat x=x+E_xe,\quad E_x=\col{I_6,0_{8\times6}}\in\R^{14\times6}.
\end{equation}
The regulated normal state $z_N=\cN(x)$ is evaluated at the physical state and hence remains continuous at each observer correction. Along the perturbed dynamics, $z_N$ is locally absolutely continuous. Since $D\cN(x)[f(x)+G(x)\kappa(x)]=A_N\cN(x)$, adding and subtracting the nominal feedback when differentiating $z_N$ gives, almost everywhere,
\begin{equation}\label{eq:exact-normal}
\dot z_N=A_Nz_N+\delta_N,
\end{equation}
where
\begin{equation}\label{eq:Delta-N}
\begin{aligned}
\delta_N={}&D\cN(x)G(x)[\kappa(\hat x)-\kappa(x)]\\
&+D\cN(x)G(x)\delta u+D\cN(x)E_vd.
\end{aligned}
\end{equation}
We differentiate each nominal coordinate only once. For example, $\dot\xi_{i,2}=\xi_{i,3}+\nabla_ph_i(p)^\top d$, so successive coordinates need not be successive time derivatives. Thus, no derivatives of the disturbances are required.

Since $A_N$ is Hurwitz, there exist $Q=Q^\top\succ0$ and $\mu>0$ such that~\cite[Thm.~18]{Sontag1998MCT}
\begin{equation}\label{eq:QN}
A_N^\top Q+QA_N\preceq-2\mu Q.
\end{equation}
For instance, solving $A_N^\top Q+QA_N=-I_{13}$ gives $\mu=1/(2\lambda_{\max}(Q))$. To bound the feedback perturbation, let $a(s)=x+sE_xe$, $0\le s\le1$. Whenever the segment $[x,\hat x]$ lies in $\cK_+$,
\[
\kappa(\hat x)-\kappa(x)=\int_0^1D\kappa(a(s))E_xe\,ds.
\]

For $P$ satisfying~\eqref{eq:endpoints}, define
\[
\begin{aligned}
B_e(x,a)&=Q^{1/2}D\cN(x)G(x)D\kappa(a)E_xP^{-1/2},\\
B_d(x)&=Q^{1/2}D\cN(x)E_v,\\
B_u(x)&=Q^{1/2}D\cN(x)G(x)R_u^{-1/2}.
\end{aligned}
\]
The corresponding sensitivity constants
\begin{equation}\label{eq:sensitivity-constants}
\begin{aligned}
L_e&=\max_{x,a\in\cK_+}\norm{B_e(x,a)}_2,\\
L_j&=\max_{x\in\cK_+}\norm{B_j(x)}_2,\qquad j\in\{d,u\},
\end{aligned}
\end{equation}
are finite by continuity and compactness.

In the weighted normal coordinates, the integrand of the feedback perturbation is $B_e(x,a(s))P^{1/2}e$. Bounding its norm and those of $B_d(x)d$ and $B_u(x)R_u^{1/2}\delta u$ gives
\begin{equation}\label{eq:normal-forcing}
\norm{\delta_N}_Q\le L_e\norm{e}_P+L_d\bar d+L_u\bar u.
\end{equation}

Along the unforced normal dynamics, $\frac{d}{dt}(z_N^\top Qz_N)\le-2\mu z_N^\top Qz_N$. Hence $\norm{e^{A_Nt}}_{Q\to Q}\le e^{-\mu t}$ for $t\ge0$.

\subsection{\texorpdfstring{Multirate output-feedback path following}{Multirate output-feedback path following}}\label{sec:multirate-stability}
Let $t_0=t_{k_0}$, with $e(t_0)$ taken immediately after correction. Write $y_N=\norm{z_N}_Q$ and let $w_N(t)=L_e\norm{e(t)}_P+L_d\bar d+L_u\bar u$. We distinguish the post-correction bound $E$ from the intersample bound $F$ and choose a bound $Y$ on $y_N$ as follows.
\begin{equation}\label{eq:joint-radii}
\begin{aligned}
E&\ge\max\left\{\norm{e(t_0)}_P,\frac{\delta_o}{1-\rho_o}\right\},\\
F&\eqdef\Gamma E+D_o,\\
Y&\ge\max\left\{y_N(t_0),\frac{L_eF+L_d\bar d+L_u\bar u}{\mu}\right\}.
\end{aligned}
\end{equation}
For the ultimate estimation-error bound $H_e$ of Lemma~\ref{lem:observer}, define
\begin{equation}\label{eq:ultimate-perturbation}
H_\delta\eqdef L_eH_e+L_d\bar d+L_u\bar u.
\end{equation}

\begin{theorem}[Multirate output-feedback path following]\label{thm:closed-loop}
Consider the quadrotor~\eqref{eq:distplant} under $u_c=\kappa(\hat x)$ with the observer of Section~\ref{sec:observer}. Let Assumptions~\ref{ass:regularity} and~\ref{ass:bounds} hold and choose the observer gains to satisfy~\eqref{eq:endpoints} with a common $P=P^\top\succ0$ and $0<\rho_o<1$. Let $Q=Q^\top\succ0$ and $\mu>0$ satisfy~\eqref{eq:QN}. For every admissible measurement sequence, the following properties hold on any interval $[t_0,t]$ throughout which $[x,\hat x]\subset\cK_+$.
\begin{enumerate}
\item[(i)] \emph{Estimation and normal-error bounds.} The estimation error satisfies the bounds established in Lemma~\ref{lem:observer}, both at and between successive measurement instants. Furthermore, the regulated normal error satisfies
\begin{equation}\label{eq:comparison}
\begin{aligned}
y_N(t)\le{}&e^{-\mu(t-t_0)}y_N(t_0)\\
&+\int_{t_0}^t e^{-\mu(t-s)}w_N(s)\,ds.
\end{aligned}
\end{equation}
For $E,F,Y$ as in~\eqref{eq:joint-radii}, $y_N\le Y$ throughout the interval, while $\norm{e}_P\le E$ immediately after each correction and $\norm{e}_P\le F$ between corrections. Thus $\{(x,e):\norm{\cN(x)}_Q\le Y,\ \norm{e}_P\le E\}$ is forward invariant at post-correction instants relative to the stated region.
\item[(ii)] \emph{Nominal invariance and exponential attraction.} Under nominal conditions, if the augmented state starts in \(\mathcal M^\star\), it remains in \(\mathcal M^\star\) during flows and measurement corrections for as long as the stated segment condition holds. Furthermore, for any $0<\lambda<\min\{\mu,\lambda_e\}$, there exists a constant $C>0$, independent of the admissible measurement sequence and the particular solution, such that
\begin{equation}\label{eq:joint-exp}
\begin{aligned}
\norm{\col{z_N(t),e(t)}}_2\le{}&Ce^{-\lambda(t-t_0)}\\
&\cdot\norm{\col{z_N(t_0),e(t_0)}}_2.
\end{aligned}
\end{equation}
Thus, the regulated normal state and the estimation error satisfy a uniform exponential estimate, while the phase along the prescribed path remains free.

\item[(iii)] \emph{Ultimate error bounds.} If the solution exists for all $t\ge t_0$ and $[x(t),\hat x(t)]\subset\cK_+$ throughout, then the estimation error satisfies~\eqref{eq:He} and
\begin{equation}\label{eq:normal-ultimate}
\limsup_{t\to\infty}\norm{z_N(t)}_Q\le\frac{H_\delta}{\mu}.
\end{equation}
\end{enumerate}
\end{theorem}

\begin{remark}
The cancellation in the observer error dynamics allows us to analyze the interconnection as a cascade. The observer and nominal controller can be designed separately, although the resulting bounds depend on both sets of gains. Once $\lambda_e\ge\mu$, increasing $\lambda_e$ alone does not improve the guaranteed decay rate. The observer gains still influence the response to noise and disturbances.
\end{remark}

Since the phase is free, small normal errors alone need not keep the quadrotor in the regular operating region. We now give conditions ensuring that the estimates hold for all time.

For a closed path, Assumption~\ref{ass:regularity}(ii) places the entire zero set of $\cN$ in the interior of $\cK_+$. Thus, by compactness,
\begin{equation}\label{eq:normal-margin}
r_{\partial}\eqdef\min_{x\in\partial\cK_+}\norm{\cN(x)}_Q>0.
\end{equation}
Choose $0<r_x<r_{\partial}$ and define
\begin{equation}\label{eq:containment-set}
\mathcal V\eqdef\{x\in\cK_+:\norm{\cN(x)}_Q\le r_x\}.
\end{equation}
Then $\mathcal V$ is a compact neighborhood of $\cX^\star$ in $\operatorname{int}(\cK_+)$. With $\epsilon_x=\dist(\mathcal V,\partial\cK_+)>0$, choose
\begin{equation}\label{eq:observer-margin}
0<r_e<\frac{\epsilon_x}{\norm{E_xP^{-1/2}}_2}.
\end{equation}
For $x\in\mathcal V$ and $\norm e_P\le r_e$, every point of $[x,\hat x]$ is within $\norm{E_xP^{-1/2}}_2 r_e$ of $x$. The entire segment therefore lies in $\operatorname{int}(\cK_+)$.

We use the following geometric observation for both the path and the augmented manifold. Consider a continuously differentiable map whose Jacobian has full row rank on its compact zero set. At each zero, surjectivity of the derivative gives a local bound on the distance to the zero set in terms of the residual norm~\cite[Sec.~5D]{DontchevRockafellar2009}. The reverse estimate follows from local Lipschitz continuity. Compactness gives uniform constants, and both estimates extend to any compact subset of the domain since the ratio of the two quantities is continuous and positive away from the zero set.

In particular, $h(p)=\col{h_1(p),h_2(p)}=C_hz_N$, where $C_h\in\R^{2\times13}$ selects the first coordinate of each transverse chain. Since $D_ph$ has rank two on $\cC$, there exists $c_{\cC}>0$ such that
\begin{equation}\label{eq:path-distance}
\dist(p,\cC)\le c_{\cC}\norm{h(p)}_2
\end{equation}
for all positions corresponding to $x\in\mathcal V$.

\begin{corollary}[Local forward containment and geometric path following]\label{cor:contain}
Under the hypotheses of Theorem~\ref{thm:closed-loop}, let $\cC$ be closed and suppose $x(t_0)\in\mathcal V$. For $E,F,Y$ satisfying~\eqref{eq:joint-radii}, assume
\begin{equation}\label{eq:containment-margin}
Y<r_x,\qquad F<r_e.
\end{equation}
Then, for every admissible measurement sequence, the solution exists for all $t\ge t_0$, with $x(t)\in\mathcal V$ and $[x(t),\hat x(t)]\subset\cK_+$. The estimates of Theorem~\ref{thm:closed-loop} thus hold for all time. Under nominal conditions, $\cM^\star$ is invariant and locally uniformly exponentially attractive, with the phase remaining free. Under bounded measurement noise and plant disturbances,
\begin{equation}\label{eq:geometric-ultimate}
\limsup_{t\to\infty}\dist(p(t),\cC)
\le \frac{c_{\cC}\norm{C_hQ^{-1/2}}_2}{\mu}H_\delta.
\end{equation}
\end{corollary}

Choosing the smallest admissible $E$ and $Y$, we require $x(t_0)\in\mathcal V$, $y_N(t_0)<r_x$, $F<r_e$ and $L_eF+L_d\bar d+L_u\bar u<\mu r_x$. For fixed feasible controller and observer parameters, sufficiently small initial errors, disturbances and measurement noise satisfy these conditions. The admissible errors depend on the feasibility margins and sensitivity constants.

Measurement noise enters through the observer, input mismatch acts directly on the plant, and acceleration mismatch affects both. The maximum prediction interval influences $D_o$, while the observer gains and $\rho_o$ determine the effect of successive noisy measurements.

Under the conditions of Corollary~\ref{cor:contain}, the ultimate bounds are independent of the initial errors. This completes objectives~\ref{goal:1}--\ref{goal:3} of Problem~\ref{prob:main}.

Numerical evaluation requires estimates of the sensitivity constants over the entire operating region. The resulting bounds may therefore be conservative and do not directly characterize the RMS path error under stochastic measurement noise.

\subsection{\texorpdfstring{Alternative progression laws}{Alternative progression laws}}
To vary the progression speed, reverse direction or follow a moving target, we replace $w_s$ by $\widetilde w_s(x,t)$ while retaining the observer and the transverse and yaw laws. This gives
\begin{equation}\label{eq:kappa-alternative}
\begin{aligned}
\widetilde\kappa(x,t)&=\cD(x)^{-1}\big(\widetilde w(x,t)-b_T(x)\big),\\
\widetilde w(x,t)&=\col{-K_1\xi_1,-K_2\xi_2,\widetilde w_s(x,t),w_\psi}.
\end{aligned}
\end{equation}
As before, we implement the feedback using the estimated state, i.e., $u_c=\widetilde\kappa(\hat x,t)$.

Under nominal full-state feedback, $\dot\xi_\perp=A_\perp\xi_\perp$, where $A_\perp=\operatorname{blkdiag}(A_4-B_4K_1,A_4-B_4K_2)$ is Hurwitz. Although $\widetilde w_s$ does not enter these dynamics, it can affect their sensitivity to estimation errors.

We require $\widetilde\kappa$ to be locally bounded, piecewise continuous in time and continuously differentiable in the state on a neighborhood of the admitted state-reference pairs. For each admitted reference, the prescribed inputs must be feasible and $D_x\widetilde\kappa$ must be uniformly bounded over the admitted states and times, including all points on the segments $[x,\hat x]$. In evaluating the feedback along each such segment, we use the same reference and compatible local phase coordinates.

For the transverse dynamics, we use the same notation as in Theorem~\ref{thm:closed-loop}, with the subscript $\perp$. In particular, $Q_\perp$ and $\mu_\perp$ satisfy~\eqref{eq:QN} with $A_\perp$ in place of $A_N$, and
\[
H_{\delta,\perp}=L_{e,\perp}H_e+L_{d,\perp}\bar d+L_{u,\perp}\bar u.
\]

\begin{corollary}[Alternative progression laws]\label{cor:progression}
Let Assumptions~\ref{ass:regularity}(i) and~\ref{ass:bounds} hold and choose observer gains satisfying~\eqref{eq:endpoints} for a common $P=P^\top\succ0$ and $0<\rho_o<1$. Consider $u_c=\widetilde\kappa(\hat x,t)$ on any interval $[t_0,t]$ where $[x,\hat x]\subset\cK_+$ and the stated regularity and feasibility conditions hold. The bounds of Theorem~\ref{thm:closed-loop}(i) apply uniformly over admissible measurement sequences with $\xi_\perp$ in place of $z_N$ and the corresponding transverse constants. Under nominal conditions,
\[
\cM_\perp^\star=\{(x,\hat z):\xi_\perp(x)=0,\ \hat z=\col{p,v}\}
\]
is invariant during flows and corrections relative to this region. The transverse and estimation errors satisfy~\eqref{eq:joint-exp} uniformly for any $0<\lambda<\min\{\mu_\perp,\lambda_e\}$, without requiring convergence of the progression error. For bounded noise and disturbances, suppose the solution exists and the segment and state-reference conditions hold for all $t\ge t_0$. If~\eqref{eq:path-distance} holds throughout the admitted region, then
\begin{equation}\label{eq:transverse-ultimate}
\limsup_{t\to\infty}\dist(p(t),\cC)
\le \frac{c_{\cC}\norm{C_{h,\perp}Q_\perp^{-1/2}}_2}{\mu_\perp}H_{\delta,\perp},
\end{equation}
where $C_{h,\perp}$ selects the first coordinate of each transverse chain.
\end{corollary}

The transverse estimate alone does not ensure containment of the full state. This also depends on the tangential motion and feasibility of the resulting inputs.

For the moving target used in Section~\ref{sec:simulations}, let $s_d(t)$ denote its prescribed phase. Assume $s_d$ is three times continuously differentiable with bounded first three derivatives, $s_d^{(3)}$ is locally absolutely continuous and $s_d^{(4)}$ is piecewise continuous and bounded.

Since the phase has relative degree four, we select
\begin{equation}\label{eq:target-law}
\widetilde w_s(x,t)=s_d^{(4)}(t)-
\sum_{j=0}^3 k_{sj}\big(L_f^j\pi_s(x)-s_d^{(j)}(t)\big),
\end{equation}
where $L_f^0\pi_s=\pi_s$ and $s_d^{(0)}=s_d$. Under nominal full-state feedback, the phase error $\widetilde s=\pi_s-s_d$ satisfies
\[
\widetilde s^{(4)}+\sum_{j=0}^3 k_{sj}\widetilde s^{(j)}=0
\]
almost everywhere. Thus, choosing the corresponding polynomial to be Hurwitz gives exponential convergence of the phase error and its first three derivatives on the admitted interval. The gains need not coincide with those used for speed regulation in Section~\ref{sec:tfl}.

For $s_d(t)=s_0+v_dt$, the term $-k_{s0}(\pi_s-s_d)$ corrects accumulated phase error. Under estimated-state feedback, Corollary~\ref{cor:progression} concerns the transverse error.

\begin{remark}
On a closed path, we evaluate $\pi_s-s_d$ in compatible local charts throughout the segment joining the true and estimated states. For arc length, this amounts to a consistent lift modulo the path length. A wrapped phase error must avoid its discontinuities. Other regular path parameters are admissible, in which case physical speed also depends on the parameterization.
\end{remark}

\setlength{\textfloatsep}{13pt plus 2pt minus 2pt}
\setlength{\dbltextfloatsep}{13pt plus 2pt minus 2pt}
\section{Simulations and Hardware Experiments}\label{sec:simulations}
In this section, we evaluate the proposed observer and TFL controller through simulations and flight experiments on a Crazyflie quadrotor. We investigate nominal convergence, sensitivity to measurement noise and the effect of the translational state estimates on path-following performance. We first use the compiled flight firmware in simulation and subsequently evaluate its onboard implementation.

\subsection{Simulations}\label{sec:sims}
\subsubsection{\texorpdfstring{Simulation setup}{Simulation setup}}\label{sec:sim-setup}
We used CrazySim~\cite{crazysim} with the MuJoCo physics engine~\cite{todorov2012mujoco} and the compiled Crazyflie flight firmware. For the nominal response and estimator comparisons, we used the default $37.9$~g model with rotor drag, an $88$~ms motor lag and a maximum thrust of $180$~mN per rotor, unless otherwise stated.

For the spatial path, the camera noise studies and the comparisons with the flights, we used moving-target regulation and a second CrazySim configuration. We identified the drag moment coefficient ($0.84$~mN\,m per m/s), random gust moment ($0.067$~mN\,m RMS) and motor time constant ($50$~ms) from earlier flights, and assumed a thrust scale of $0.98$. We retained the mass ($43.4$~g) and inertia of this CrazySim configuration and modeled position noise and measurement gaps using Lighthouse logs. Neither the path error nor the later flights in Table~\ref{tab:hw-17dec} were used for the fit.

We first consider a horizontal circular path defined by
\[
\begin{aligned}
h_1(p)&=(p_1-c_1)^2+(p_2-c_2)^2-R_c^2,\\
h_2(p)&=p_3-z_\star,\\
\pi_s(p)&=R_c\operatorname{atan2}(p_2-c_2,p_1-c_1),
\end{aligned}
\]
where $R_c=0.4$~m, $(c_1,c_2)=(0.5,0)$~m and $z_\star=0.8$~m. For the constant-speed law of Section~\ref{sec:tfl}, the transverse poles are placed at $-2\pm4\mathrm{i}$ and $-7.5\pm1.5\mathrm{i}$, and the progression and yaw poles at $-3$. Thus, the slowest modes of $A_N$ have an exponential envelope proportional to $e^{-2t}$.

For the constant-speed comparisons, we sampled position at $30$~Hz with errors uniformly distributed over a ball of radius $\bar n$. Unless otherwise stated, the observer used $q=0.8$, predicted at $1$~kHz and corrected at each position measurement. We evaluated TFL at $250$~Hz. The $1$~ms simulation step gave intervals of $33$ or $34$~ms, both within the range verified in Section~\ref{sec:jitter}. We assumed exact attitude and body angular velocity.

Each constant-speed simulation included takeoff, $50$~s of path following and landing. For the circle, the physical path-following error is
\[
\dist(p,\cC)=\sqrt{(r_p-R_c)^2+(p_3-z_\star)^2},
\]
where $r_p=\sqrt{(p_1-c_1)^2+(p_2-c_2)^2}$. We report the RMS distance over $30$--$50$~s and the achieved speed.

\subsubsection{\texorpdfstring{Nominal convergence and estimation performance}{Nominal convergence and estimation performance}}\label{sec:sim-noise}
\begin{figure}[!t]
\centering\includegraphics[width=0.95\columnwidth]{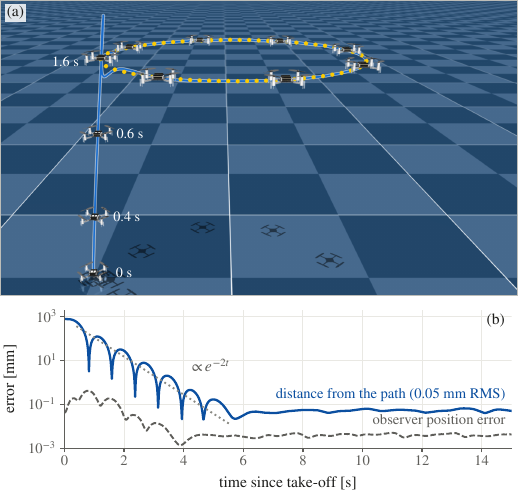}
\caption{Nominal flight at $0.2$~m/s in the physics engine MuJoCo, without camera noise or drag and with $1$~ms motors. (a)~Quadrotor positions at successive instants after takeoff, with the desired path $\cC$ (yellow dots) and the path flown (blue). (b)~Distance from the path and observer position error ($0.25$~s moving RMS). The dotted line illustrates the decay rate $e^{-2t}$ of the slowest nominal transverse modes.}
\label{fig:nominal}
\end{figure}

To examine the near-ideal response, we removed rotor drag and measurement noise and reduced the motor lag to $1$~ms. Starting $0.79$~m from the circle, the quadrotor approached within $2.6$~mm of the path in $3$~s, with a subsequent RMS error of $0.05$~mm (Fig.~\ref{fig:nominal}). The decay is consistent with the slowest nominal transverse modes. We have not verified that this initial condition lies in the neighborhood of Corollary~\ref{cor:contain}. The observer position error remained below $0.53$~mm during takeoff, consistent with the cancellation in~\eqref{eq:error}.

To examine the effect of measurement noise, we propagated~\eqref{eq:error} using the recorded measurement intervals. The predicted intersample RMS errors were $0.41\,\bar n$ in position and $1.22\,\bar n~\mathrm{s}^{-1}$ in velocity. For independent errors uniformly distributed over a ball of radius $\bar n$, the RMS contribution of noise to the finite-difference velocity at $30$~Hz is
\[
\frac{\sqrt{\mathbb E\norm{n_k-n_{k-1}}_2^2}}{\Delta_p}
=\sqrt{\frac65}\frac{\bar n}{\Delta_p}
\approx33\,\bar n~\mathrm{s}^{-1}.
\]

Without measurement noise, the velocity estimation error ranged from $8$ to $48$~mm/s at speeds of $0.1$--$0.5$~m/s, consistent with the drag omitted from the predictor. Combining this RMS error and the predicted noise contribution in quadrature, neglecting their cross term, gave agreement within $4\%$ of the simulated velocity RMS error in all $16$ flights with $\bar n=5$--$20$~mm.

\subsubsection{\texorpdfstring{Comparison with alternative estimation strategies}{Comparison with alternative estimation strategies}}\label{sec:common-rate}
We compared three ways of supplying position and velocity to the constant-speed TFL law at $250$~Hz. We either held the latest position and finite-difference velocity or predicted both states with the observer or a Kalman predictor~\cite{kalman1960}. Both predictors used the same nominal model, thrust and attitude. The Kalman predictor also used the simulated camera error covariance ($\bar n=10$~mm). We tuned both predictors on separate runs and report the best observer setting from those runs, $q=0.7$, and the usual $q=0.8$.

Both predictors reduced the RMS path error by factors of $3.6$--$6.8$ relative to held measurements (Table~\ref{tab:v16}). The observer with $q=0.7$ and the Kalman predictor gave comparable errors. The Kalman predictor gave the smallest RMS error at $0.3$~m/s commanded. The observer requires no online covariance propagation or gain computation.

Despite small path errors, all three strategies fell short of the commanded speed. With $q=0.8$, for instance, the quadrotor achieved $0.132$~m/s for a command of $0.2$~m/s. We return to this distinction in Section~\ref{sec:hw-law}.

\begin{figure*}[!tb]
\centering
\makebox[\textwidth][l]{\hspace*{0.00337\textwidth}%
\includegraphics[width=0.94\textwidth]{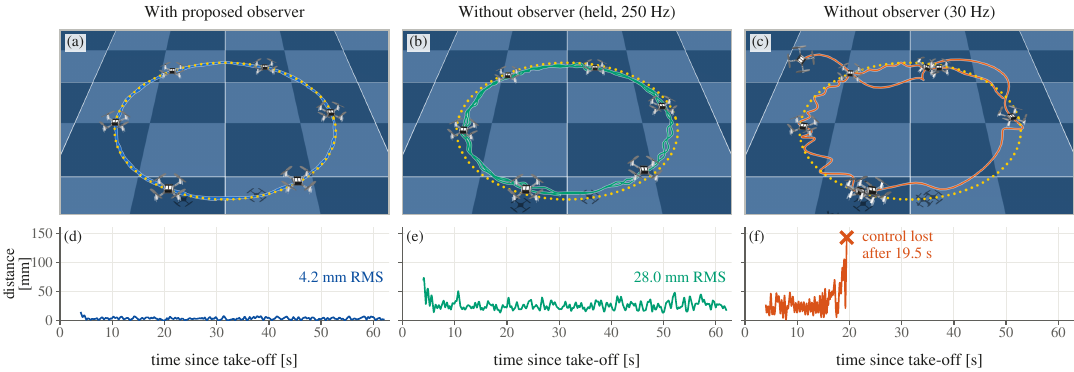}}
\caption{Translational feedback in MuJoCo at $0.2$~m/s commanded, with a $30$~Hz camera and $\bar n=10$~mm. (a)--(c)~Prescribed (yellow dots) and flown paths. (d)--(f)~Distance from the path. TFL runs at $250$~Hz with the observer or held measurements and at $30$~Hz with camera-rate feedback.}
\label{fig:sim-observer}
\end{figure*}

Fig.~\ref{fig:sim-observer} shows individual runs at $0.2$~m/s commanded. The RMS errors were $4.2$~mm with the observer and $28.0$~mm with held measurements. In a separate run with TFL evaluated at the camera rate, the oscillations grew until control was lost after $19.5$~s.

\begin{table}[!tb]
\centering\footnotesize
\caption{Mean RMS path error (mm) / achieved speed (m/s) over two simulations with $250$~Hz constant-speed TFL and $\bar n=10$~mm. $^\dagger$Some runs exceeded the gain-selection limits.}
\label{tab:v16}
\begin{tabular}{@{}lcc@{}}\toprule
Position and velocity from & $0.2$~m/s commanded & $0.3$~m/s commanded\\ \midrule
Held measurements$^\dagger$ & 26.6 / 0.125 & 27.6 / 0.200\\
Observer, $q=0.7$ & 3.9 / 0.135 & 5.7 / 0.206\\
Observer, $q=0.8$ & 4.2 / 0.132 & 7.7 / 0.203\\
Kalman predictor & 4.1 / 0.138 & 5.2 / 0.208\\
\bottomrule\end{tabular}
\end{table}

\subsubsection{\texorpdfstring{Spatial path and measurement noise}{Spatial path and measurement noise}}\label{sec:sim-sine-height}
We also considered a \emph{spatial path with a circular horizontal projection and sinusoidal height variation}. We retained $h_1$ and $\pi_s$ of Section~\ref{sec:sim-setup}, with $R_c=0.4$~m, and selected
\[
h_2(p)=p_3-z_\star-A\sin(2\pi(p_1-c_1)/\lambda),
\]
where $z_\star=0.6$~m, $A=0.15$~m and $\lambda=0.8$~m. The reference speed of $0.2$~m/s applies to the horizontal projection, so the speed along the spatial curve varies with its slope. With moving-target regulation and the pole factor $a=1.5$ of Section~\ref{sec:hardware}, the observer-based controller completed all three runs with RMS path errors of $6.7$--$7.8$~mm. A video of this trajectory is available at \url{https://gradslab.github.io/multirate-tfl/}.

We then simulated a $30$~Hz camera in place of the Lighthouse, using intervals of $33.3\pm3$~ms. To the base noise of $0.2$~mm per axis we added errors uniformly distributed in an ellipsoid with depth radius four times its lateral radius. The simulated EKF received positions without the added noise. We used three seeds per path and noise level on the circle and the planar sinusoid of Section~\ref{sec:hardware}.

With the design poles, the observer, held measurements and measurement-rate feedback completed $24$, $15$ and $2$ of $24$ simulated flights, respectively (Table~\ref{tab:sim-camera}). The observer gave an average RMS path error of approximately $24$~mm, with little variation across noise levels. At $a=1.5$, the observer completed all flights through a depth radius of $4$~mm, held feedback completed all flights only with base noise alone and measurement-rate feedback completed none. At $4$~mm, neither alternative completed any of the six flights.

\begin{table}[!tb]
\centering\footnotesize
\caption{Completed/attempted simulations with a $30$~Hz camera and design poles. Each column includes three runs on each of two paths. Base noise is present even at $0$~mm.}
\label{tab:sim-camera}
\begin{tabular}{@{}lcccc@{}}\toprule
Depth noise radius & $0$~mm & $4$~mm & $10$~mm & $20$~mm\\ \midrule
Observer & 6/6 & 6/6 & 6/6 & 6/6\\
Held & 6/6 & 6/6 & 3/6 & 0/6\\
$30$~Hz & 2/6 & 0/6 & 0/6 & 0/6\\
\bottomrule\end{tabular}
\end{table}

\subsection{Hardware Experiments}\label{sec:hw}
\subsubsection{\texorpdfstring{Experimental platform and implementation}{Experimental platform and implementation}}\label{sec:hardware}
We implemented the observer and TFL controller onboard a $40$~g Crazyflie~2.1 Brushless. Table~\ref{tab:hw-param} lists the update rates and controller parameters. The stock firmware computed position from the infrared sweeps of two base stations detected by the Lighthouse deck. We estimated the mass from the hover thrust just before each takeover.
During TFL operation, we disabled the stock position, velocity, attitude and body-rate controllers and computed the thrust and three torques directly. On the onboard STM32F405, the maximum recorded execution times were $0.45$~ms for one TFL evaluation and $0.71$~ms for the complete step including the observer, within the $1$~ms firmware cycle. Both the firmware and simulator use an upward $p_3$ axis, opposite to Section~\ref{sec:quadmodel}, and regulate the $Z$-$Y$-$X$ yaw angle. This angle coincides with $\psi$ when the vehicle is level.

\begin{table}[!tb]
\centering\footnotesize
\caption{Parameters of the flights in Table~\ref{tab:hw-17dec}.}\label{tab:hw-param}
\begin{tabular}{@{}ll@{}}\toprule
Mass in the law & $40.2$-$41.0$~g, from the hover thrust\\
Inertia in the law & $\operatorname{diag}(3.3,3.6,5.9)\times10^{-5}$~kg\,m$^2$\\
Rates & positions $43$~Hz, observer $1$~kHz, TFL $250$~Hz\\
Observer & $q=0.8$, $k_p=0.36$, $k_v=1.72$~s$^{-1}$\\
Transverse poles & $a(-2\pm4\mathrm{i})$, $a(-7.5\pm1.5\mathrm{i})$\\
Along-path, yaw poles & $-4a$ (four) and $-3a$ (two)\\
Pole factor & $a=1.5$, or $a=2$, $2.5$ with the lead\\
Lead & $20$~ms, smoothed over $10$~ms\\
Hand-back limits & tilt $10^\circ$, body rate $60^\circ$/s, $0.4$~m margin\\
\bottomrule\end{tabular}
\end{table}

The stock extended Kalman filter (EKF)~\cite{mueller2015fusing} supplied the attitude, and the gyroscope supplied the body rates. In the observer-based comparisons, we used one EKF velocity estimate for initialization at takeoff. Thereafter, neither EKF position nor velocity entered the observer or controller directly. Lighthouse measurements also entered the EKF and could therefore influence the attitude estimate.

We flew a horizontal circle of radius $0.4$~m at a height of $0.6$~m and a planar sinusoidal path in the vertical $x$-$z$ plane (Fig.~\ref{fig:hw-photo}). For the comparative flights, we used moving-target regulation.  For the constant-speed portion of the circle, $s_d(t)=s_0+v_dt$ with $v_d=0.2$~m/s in~\eqref{eq:target-law}. The phase difference is interpreted in compatible local charts.\par
For the planar sinusoidal path, we used $h_1=p_2-c_2$, $h_2=p_3-z_\star-A\sin(2\pi\pi_s/\lambda)$ and the horizontal coordinate $\pi_s=p_1-c_1$, with $A=0.15$~m and $\lambda=0.8$~m. The reference in~\eqref{eq:target-law} was $s_d(t)=-s_{\max}\cos(2\pi t/T_s)$, where $s_{\max}=0.4$~m and $T_s=12$~s. The reference traverses one wavelength of the smooth curve $h_1=h_2=0$, reversing at the endpoints. We use the transverse dynamics on this segment without invoking Corollary~\ref{cor:contain} for closed paths. The firmware pauses the target if it advances more than $0.5$~m ahead of the vehicle. The along-path separation remained below $0.1$~m, so this condition was inactive.
We multiplied the nominal transverse and yaw poles by $a$ and placed the four progression poles at $-4a$. Positive scaling preserves the transverse Hurwitz property in Corollary~\ref{cor:progression}. We used $a=1.5$ for most flights since at $a=1$ the RMS error on the planar sinusoidal path was about three times as large. We selected $a=2$ and $2.5$ in simulation to examine whether each feedback strategy could support faster transverse dynamics on the circle.

For the observer gains in Table~\ref{tab:hw-param}, the endpoint test of Lemma~\ref{lem:gains}(ii) gives $\rho_o=0.998$ over $17$--$180$~ms with $P=P_2\otimes I_3$ and
\[
P_2=\begin{bmatrix}1&-0.0585\\-0.0585&0.0375\end{bmatrix}.
\]
Each new Lighthouse position requires a rotation of both base stations, taking at least $18$~ms. Of approximately $8000$ reported measurement intervals in the seven observer flights of Table~\ref{tab:hw-17dec}, at most three exceeded $180$~ms, all remaining below $220$~ms. The contraction certificate does not cover these longer intervals.

The stock controller brought the quadrotor to hover at the start of the path. After takeover, TFL maintained hover for $1$~s. On the circle, it accelerated for $3$~s, held the speed command for $20$~s and braked before returning control for landing. This corresponded to $1.6$ laps at full speed and $1.8$ laps overall. The sinusoidal maneuver comprised three $6$~s passes.
The firmware returned control to the stock controller if tilt or body rates exceeded the limits in Table~\ref{tab:hw-param} or the vehicle moved more than $0.4$~m beyond the path extrema along any axis. Completion required the entire TFL maneuver without a hand-back. Unless otherwise stated, RMS path errors of the flights and the corresponding simulations are taken from $3$~s after takeover to the end of the TFL maneuver.

We compared three implementations with identical TFL gains and compensation within each setting. At $250$~Hz, we used either the observer estimates or the latest position and a velocity estimate obtained by differencing the last two positions. In the latter case, we held both values between updates. The observer corrected at each new position and neglected drag and motor lag during prediction.

In the third implementation, we evaluated TFL at each new position (about $43$~Hz) with the current attitude and body rates, holding thrust and torques between evaluations. After $28$~ms without an update, the firmware reevaluated TFL using the last position without counting it as a new measurement. Each position was processed only once.

To compensate for center-of-mass and motor offsets, we used a constant torque trim obtained by averaging the stock controller torque with a $1$~s time constant until takeover. For $a=2$ and $2.5$, we also applied a $20$~ms lead to the roll and pitch torque commands to compensate partly for the approximately $50$~ms motor lag. The derivative contribution was smoothed over $10$~ms, giving $(1+0.03s)/(1+0.01s)$ in the Laplace variable $s$. The effects of trim and lead can be included in $\delta u$ provided the bounds of Assumption~\ref{ass:bounds} hold. We have not established these bounds for the compensated digital implementation.

\begin{table}[!tb]
\centering\footnotesize
\caption{Moving-target flights with torque trim and no added noise. Entries give completed/attempted flights. Parentheses indicate RMS path error for completed on-path trials, time to hand-back for interrupted trials, or recovery time ($^\dagger$).}
\label{tab:hw-17dec}
\setlength{\tabcolsep}{1.3pt}
\begin{tabular*}{\columnwidth}{@{\extracolsep{\fill}}lcccc@{}}\toprule
Setting & $a$ & Observer & Held & $43$~Hz\\ \midrule
Circle & $1.5$ & 1/1 (9.8~mm) & 1/2 (5.5~mm, 10.1~s) & 0/1 (19.2~s)\\
Sine & $1.5$ & 1/1 (9.1~mm) & 1/1 (7.6~mm) & 0/2 (2.1~s, --)\\
Above & $1.5$ & 1/1 (1.2~s)$^\dagger$ & 2/2 (3.6, 6.7~s)$^\dagger$ & -\\
Circle & $2^{+}$ & 2/2 (4.7, 4.2~mm) & 0/2 (9.5, 11.5~s) & -\\
Circle & $2.5^{+}$ & 2/2 (4.6, 3.8~mm) & 0/2 (3.1, 3.2~s) & -\\
\bottomrule\end{tabular*}\par
\parbox{\columnwidth}{\footnotesize
$^{+}$A $20$~ms lead was applied to the roll and pitch torque commands.\par
$^\dagger$For starts $10$~cm above the circle, recovery time is the time until the height error stayed within $\pm10$~mm for the remainder of the first $10$~s.}
\end{table}

\subsubsection{\texorpdfstring{Constant-speed path following}{Constant-speed path following}}\label{sec:hw-law}
\begin{figure}[!tb]
\centering\includegraphics[width=0.95\columnwidth]{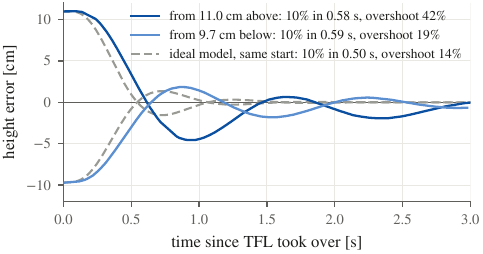}
\caption{The constant-speed law of Theorem~\ref{thm:closed-loop} with the observer and only the torque trim, after taking over $11.0$~cm above and $9.7$~cm below the circle with zero speed commanded and $a=1.5$. Dashed: ideal model with the same gains and start.}
\label{fig:hw-attract}
\end{figure}

We first examined the constant-speed law of Section~\ref{sec:tfl} with torque trim alone. In two flights with earlier firmware, we commanded zero speed and engaged TFL with the observer at $a=1.5$, initially $11.0$~cm above and $9.7$~cm below the circle (Fig.~\ref{fig:hw-attract}). The height error fell to $10\%$ of its initial magnitude in about $0.6$~s in both flights, compared with $0.5$~s for the ideal model with the same gains and initial conditions. The overshoots were $42\%$ and $19\%$, respectively, compared with $14\%$ for the ideal model, which neglects motor lag. From $3$~s onwards, the corresponding RMS path errors were $9.8$ and $5.1$~mm.

At $0.2$~m/s commanded, the quadrotor remained within $2$--$3$~cm of the circle in RMS distance in three flights with the design transverse poles and progression poles at $-4$. However, the average signed progression rates were $0.042$, $0.015$ and $-0.008$~m/s. The first two distances were evaluated using the EKF. The second flight used the observer with EKF positions at $30$~Hz, while the other two used the EKF position and velocity directly. The speed deficit was thus present with both estimation strategies.

A simple estimate illustrates the limited torque available for progression. Near hover, neglecting curvature terms and considering steady speed $v_s$, the speed-error contribution to the tangential torque magnitude is approximately $J_m k_{s1}\abs{v_d-v_s}/\g$, where $J_m$ is the mean roll and pitch inertia. At rest this gives $0.045$~mN\,m. The fitted drag moment coefficient $c_d=0.84$~mN\,m per m/s (Section~\ref{sec:sim-setup}) gives $0.17$~mN\,m at the commanded speed. Balancing these contributions for $0\le v_s\le v_d$ gives
\[
\frac{v_s}{v_d}\approx\frac{k_{s1}}{k_{s1}+c_d\g/J_m}\approx0.21,
\]
consistent with the first flight. In the other two flights, an additional opposing moment of $0.03$--$0.05$~mN\,m in the logs was comparable with the available torque and consistent with residual trim error. With progression poles at $-3$, both flights required safety hand-backs. These hand-backs alone do not establish instability.

To reduce the progression-speed deficit, we replaced the speed regulator by~\eqref{eq:target-law}, which corrects for accumulated phase error~\cite{akhtar2012,akhtar2015dynamic} while retaining the observer and transverse control law, as in Corollary~\ref{cor:progression}. In the completed circular flights of Table~\ref{tab:hw-17dec}, the quadrotor achieved $0.197$--$0.201$~m/s and remained $1$--$5$~cm behind the target on average.

\begin{figure*}[!tb]
\centering\includegraphics[width=0.91\textwidth]{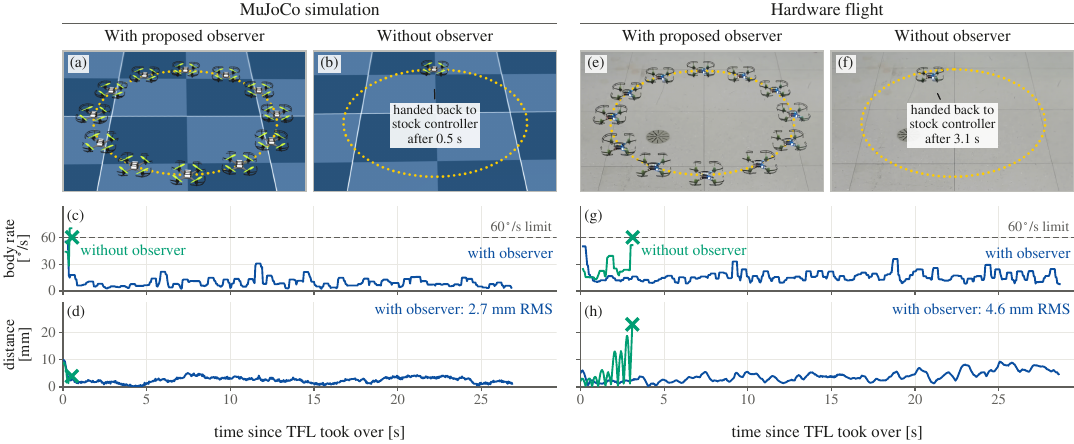}
\caption{Circular path following at $0.2$~m/s with $a=2.5$ and $20$~ms lead in simulation and on hardware. TFL uses observer estimates or held measurements at $250$~Hz. (a), (b), (e), (f)~Prescribed and flown paths over one lap or until hand-back. (c), (g)~Maximum body rate over $0.3$~s intervals. (d), (h)~Distance from the path. Crosses mark hand-backs at the body-rate limit (dashed line).}
\label{fig:hw-circle}
\end{figure*}

\subsubsection{\texorpdfstring{Comparative flight experiments}{Comparative flight experiments}}\label{sec:hw-results}
\leavevmode Table~\ref{tab:hw-17dec} summarizes the $19$ moving-target flights. The observer, held measurements and measurement-rate feedback completed $7/7$, $4/9$ and $0/3$ flights, respectively. Excluding the three recovery trials gives $6/6$, $2/7$ and $0/3$ for on-path starts. We excluded earlier trials in which the firmware could process a position twice, corrupting the finite-difference velocity.

At $a=1.5$ without lead compensation, the observer completed both on-path flights and held feedback completed two of three. Among completed flights, held feedback gave smaller RMS path errors on both paths (Table~\ref{tab:hw-17dec}).

At $43$~Hz, successive positions are typically $23$~ms apart. The reported Lighthouse noise was below $0.2$~mm per axis. For independent errors with a per-axis standard deviation of $0.2$~mm, differencing gives about $12$~mm/s per axis, or $6\%$ of the circular speed command. This illustrates why held feedback can be effective at moderate gains.

For periodic sampling and noise-free positions, a constant acceleration mismatch $d$ gives a steady post-correction velocity error of $-(k_p/k_v-\Delta_p/2)d$ by~\eqref{eq:error}. The interval average is $-(k_p/k_v)d$, or $0.209$~m/s in magnitude for $\norm d=1$~m/s$^2$. For constant actual acceleration $\dot v$, the corresponding mean error of the held backward difference is $-\Delta_p\dot v$, or $0.023$~m/s for $\norm{\dot v}=1$~m/s$^2$. In general, $\dot v$ and $d$ differ.

At $a=2$ and $2.5$, with the same $20$~ms lead applied to both strategies, the observer completed all four circular flights with RMS path errors of $3.8$--$4.7$~mm. All four flights with held measurements exceeded the body-rate limit of $60^\circ$/s and required safety hand-backs (Fig.~\ref{fig:hw-circle}). At $a=2.5$ in the example shown, the simulator underestimated the RMS error with the observer ($2.7$~mm compared with $4.6$~mm on hardware). Both the poles and compensation differed from the $a=1.5$ setting.

In the first $3$~s of the eight trials with faster nominal poles, roll and pitch torque commands fluctuated two to three times as much with held feedback as with the observer. At $a=1.5$ with an on-path start, the fluctuations were comparable.

\begin{figure}[!tb]
\centering\includegraphics[width=0.91\columnwidth]{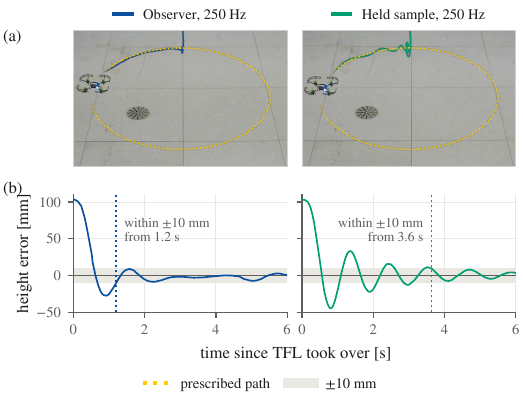}
\caption{Recovery from $10$~cm above the circle with $a=1.5$ and no lead. (a)~Prescribed (yellow dots) and flown paths $6$~s after takeover. (b)~Height error. Dotted lines mark entry into the $\pm10$~mm band for the remainder of the first $10$~s.}
\label{fig:hw-offpath}
\end{figure}

\subsubsection{\texorpdfstring{Recovery and noncircular path following}{Recovery and noncircular path following}}\label{sec:hw-sine}
We next engaged TFL $10$~cm above the circle with $a=1.5$ and no lead (Fig.~\ref{fig:hw-offpath}). All three flights were completed. Recovery took $1.2$~s with the observer and $3.6$ and $6.7$~s with held feedback (Table~\ref{tab:hw-17dec}). The respective overshoots below the circle were $27$, $44$ and $33$~mm, and the RMS path errors beyond $10$~s were $7.1$, $6.2$ and $6.0$~mm. The height error later reached $12.9$~mm with the observer.

Figs.~\ref{fig:hw-circle} and~\ref{fig:hw-offpath} each show one pair of flights. Fig.~\ref{fig:hw-photo} compares the observer with held feedback on the circle at $a=2.5$ and with measurement-rate feedback on the planar sinusoidal path at $a=1.5$.

\begin{figure}[!tb]
\centering\includegraphics[width=0.91\columnwidth]{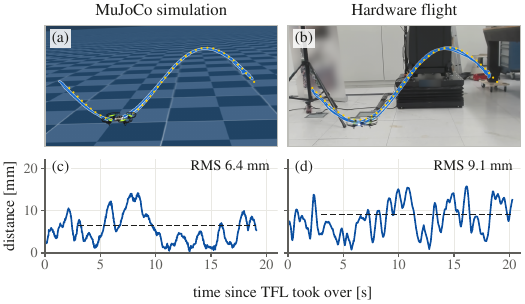}
\caption{Planar sinusoidal path with the observer at $a=1.5$ in simulation and on hardware. (a), (b)~Quadrotor position at one instant, prescribed path (yellow dots) and path flown (blue). (c), (d)~Distance from the path. Dashed lines indicate the RMS error from $3$~s onwards.}
\label{fig:hw-sine}
\end{figure}

On the planar sinusoidal path, the quadrotor climbed and descended while reversing direction at the two endpoints (Fig.~\ref{fig:hw-sine}). With the same controller code, commands and gains ($a=1.5$), the observer-based controller completed the maneuver in simulation and on hardware. The RMS path errors were $6.4$ and $9.1$~mm, respectively, compared with $8.1$~mm for the simulated circle. On the sinusoidal path, the vehicle reached $0.35$~m/s and remained within $11$~cm of the target.

\subsection{\texorpdfstring{Discussion and Limitations}{Discussion and Limitations}}\label{sec:limitations}
The benefit of the observer depended on the gains and measurement quality. With low-noise Lighthouse positions and moderate gains, held feedback gave comparable or smaller RMS errors in completed flights. With the observer, recovery was faster at moderate gains and more flights were completed at higher gains. The camera simulations illustrate the sensitivity of finite differences to measurement noise.

For each tested combination of setting and feedback strategy, Table~\ref{tab:hw-17dec} includes only one or two flights. We tested faster nominal poles only on the circle and used a single circular speed command of $0.2$~m/s. Since independent motion capture was unavailable, we scored the comparative flights using the same Lighthouse positions supplied to the feedback system. A static check at five corners of $0.6$~m floor tiles indicated a scale discrepancy of $+1.2\%$ and an RMS residual of $2.7$~mm after scale correction. This check does not characterize dynamic measurement uncertainty.

The disturbance analysis covers digital implementation, latency, motor dynamics, saturation, attitude errors, aerodynamic mismatch, trim, lead and supervisory changes to the reference only insofar as their effects enter through the assumed channels and satisfy the stated bounds. The contraction certificate does not cover measurement interruptions exceeding $180$~ms. We have not established a numerical error bound for the physical quadrotor.

\section{Conclusions}\label{sec:conclusion}
In this paper, we developed a six-state observer with explicit correction gains for quadrotor path following using transverse feedback linearization under multirate sensing. Under nominal conditions, we established exponential convergence of the estimation error for admissible measurement intervals and local uniform exponential attraction of the augmented path-following manifold for constant-speed progression. We also derived intersample estimation-error bounds and an ultimate path-error bound under measurement noise and plant disturbances.

We implemented the observer and fully coupled TFL law onboard a $40$~g Crazyflie quadrotor without a separate attitude controller. Small path errors did not guarantee the commanded progression speed. At moderate gains, held measurements gave smaller RMS errors in the completed on-path trials. With faster nominal poles and identical lead compensation, the observer-based controller completed all four circular flights with RMS path errors of $3.8$--$4.7$~mm measured using Lighthouse, whereas all four flights with held measurements required safety hand-backs.

Future work will address disturbance compensation for speed regulation, the effects of motor dynamics, digital implementation and attitude estimation errors on closed-loop stability, and flight experiments with an onboard camera.

\appendix[Proofs]

\begin{proof}[Proof of Lemma~\ref{lem:gains}]
At $\Delta=\Delta_p$, the gains in~\eqref{eq:gains} give $\det M_2=1-k_p=q^2$ and $\operatorname{tr}M_2=2-k_p-k_v\Delta_p=2q$. Thus, the characteristic polynomial of $M_2$ is $(\lambda-q)^2$, proving (i) since $M_e=M_2\otimes I_3$.

For (ii), a contraction bound valid throughout the interval must hold at both endpoints. Conversely, suppose that $M_-$ and $M_+$ both contract by a factor of at most $\rho_o$ in the same $P$-norm. Since $M_e$ is affine in $\Delta$, we can write $M_e(\Delta)=(1-\theta)M_-+\theta M_+$ for some $\theta\in[0,1]$. The triangle inequality gives
\[
\begin{aligned}
\norm{M_e(\Delta)}_{P\to P}
&\le (1-\theta)\norm{M_-}_{P\to P}+\theta\norm{M_+}_{P\to P}\\
&\le\rho_o,
\end{aligned}
\]
which establishes the contraction over the entire interval, including the case $\Delta_{\min}=\Delta_{\max}$.
\end{proof}

\begin{proof}[Proof of Lemma~\ref{lem:observer}]
For $0\le h\le\Delta_k$, the predicted error before correction at $t_k+h$ is $\Phi_e(h)e(t_k^+)+w_k(h)$. Since
\[
\norm{w_k(h)}_P\le h\Gamma\norm{P^{1/2}E_6}_2\bar d\le D_o,
\]
the intersample error is bounded by $\Gamma E_k+D_o$. At the next correction, Lemma~\ref{lem:gains}(ii) gives
\[
E_{k+1}\le\rho_oE_k+J_PD_o+N_P\bar n=\rho_oE_k+\delta_o.
\]
Iterating this inequality from $k_0$ gives (i). Since the measurement intervals are bounded above and away from zero, $k\to\infty$ as $t\to\infty$. Thus $\limsup_{k\to\infty}E_k\le\delta_o/(1-\rho_o)$. The intersample bound $\Gamma E_k+D_o$ then gives (ii). For $d=0$ and $n_k=0$, let $t\in[t_k,t_{k+1})$. Since $t-t_{k_0}\le(k-k_0+1)\Delta_{\max}$,
\[
\norm{e(t)}_P\le\Gamma\rho_o^{k-k_0}E_{k_0}
\le C_e e^{-\lambda_e(t-t_{k_0})}E_{k_0}.
\]
This establishes (iii).
\end{proof}

\begin{proof}[Proof of Theorem~\ref{thm:closed-loop}]
\emph{(i)} The common acceleration cancels irrespective of the control input, so Lemma~\ref{lem:observer} applies. The observer corrections leave $z_N$ unchanged. Variation of constants for the locally integrable perturbation~\cite[App.~C, (C.26)]{Sontag1998MCT} therefore gives
\[
z_N(t)=e^{A_N(t-t_0)}z_N(t_0)
+\int_{t_0}^t e^{A_N(t-s)}\delta_N(s)\,ds.
\]
Since $\norm{e^{A_Nh}}_{Q\to Q}\le e^{-\mu h}$ for $h\ge0$, taking the $Q$-norm and using $\norm{\delta_N(s)}_Q\le w_N(s)$ yields~\eqref{eq:comparison}. Since $\rho_o E+\delta_o\le E$, the post-correction errors remain bounded by $E$ and the intersample errors by $\Gamma E+D_o=F$. Hence $w_N\le\mu Y$. With $h=t-t_0$, we obtain
\[
y_N(t)\le e^{-\mu h}y_N(t_0)+(1-e^{-\mu h})Y\le Y.
\]

\emph{(ii)} Under nominal conditions, zero estimation error is preserved during flows and corrections. In this case $\dot z_N=A_Nz_N$, so $z_N=0$ is also preserved. For arbitrary initial errors, $w_N(s)\le L_e C_e e^{-\lambda_e(s-t_0)}\norm{e(t_0)}_P$. For $0<\lambda<\min\{\mu,\lambda_e\}$,
\[
\int_0^h e^{-\mu(h-s)}e^{-\lambda_e s}\,ds
\le\frac{e^{-\lambda h}}{\mu-\lambda}.
\]
Indeed, after factoring out $e^{-\lambda h}$, the integrand is bounded by $e^{-(\mu-\lambda)(h-s)}$ since $\lambda<\lambda_e$. Thus $y_N(t)$ is bounded by
\[
e^{-\lambda h}\left(y_N(t_0)+
\frac{L_e C_e}{\mu-\lambda}\norm{e(t_0)}_P\right).
\]
The observer estimate and equivalence of norms give~\eqref{eq:joint-exp} with a constant independent of the measurement sequence.

\emph{(iii)} By Lemma~\ref{lem:observer}, for each $\varepsilon>0$ there exists $T_\varepsilon$ such that $\norm{e(t)}_P\le H_e+\varepsilon$ for all $t\ge T_\varepsilon$. Consequently, $w_N(t)\le H_\delta+L_e\varepsilon$. Starting the comparison at $T_\varepsilon$, the initial response decays to zero and the forced response is bounded by $(H_\delta+L_e\varepsilon)/\mu$. Letting $\varepsilon$ tend to zero proves the claim.
\end{proof}

\begin{proof}[Proof of Corollary~\ref{cor:contain}]
Initially $y_N(t_0)\le Y<r_x$ and $\norm{e(t_0)}_P\le E\le F<r_e$, since $\Gamma\ge1$. As long as $x\in\mathcal V$ and $\norm e_P\le r_e$, the segment condition holds. Up to a first exit, Theorem~\ref{thm:closed-loop} gives $y_N\le Y$ and $\norm e_P\le F$. These strict margins exclude a first exit during a flow, since $y_N=r_x$ on $\partial\mathcal V$. A correction leaves $x$ unchanged and gives $E_k\le\rho_o E+\delta_o\le E$, so it cannot cause an exit either.

The pair $(x,e)$ thus remains in the compact set $\mathcal V\times\{e:\norm e_P\le r_e\}$ inside the regular domain. The flow dynamics are locally Lipschitz in the state with measurable, essentially bounded disturbances. Hence the solution extends to each successive measurement instant~\cite[Prop.~C.3.6]{Sontag1998MCT}. Since $\Delta_k\ge\Delta_{\min}>0$, the corrections cannot accumulate in finite time.

Under nominal conditions we may choose $E=\norm{e(t_0)}_P$, $F=\Gamma E$ and $Y=\max\{y_N(t_0),L_eF/\mu\}$. By continuity and compactness, $x(t_0)\in\mathcal V$ and the strict margins hold for all initial conditions sufficiently close to $\cM^\star$. To interpret the exponential estimate geometrically, let $\mathcal E(x,\hat z)=\col{\cN(x),e}$. Its Jacobian
\[
D\mathcal E=\begin{bmatrix}
D\cN(x)&0\\
-D_x\col{p,v}&I_6
\end{bmatrix}
\]
has rank nineteen since $\cN$ comprises thirteen independent coordinates. The zero set $\cM^\star$ of $\mathcal E$ is the graph of $\col{p,v}$ over the compact manifold $\cX^\star$. Applying the geometric argument of Section~\ref{sec:multirate-stability} to $\mathcal E$ gives
\[
\begin{aligned}
\underline c_{\mathcal M}\dist((x,\hat z),\cM^\star)
&\le \norm{\mathcal E(x,\hat z)}_2\\
&\le\overline c_{\mathcal M}\dist((x,\hat z),\cM^\star)
\end{aligned}
\]
with positive constants on the compact image of the above set under $(x,e)\mapsto(x,\col{p,v}+e)$. The nominal estimate of Theorem~\ref{thm:closed-loop}(ii) therefore gives
\[
\begin{aligned}
&\dist((x(t),\hat z(t)),\cM^\star)\\
&\quad\le C\frac{\overline c_{\mathcal M}}{\underline c_{\mathcal M}}
e^{-\lambda(t-t_0)}\dist((x(t_0),\hat z(t_0)),\cM^\star).
\end{aligned}
\]
The phase remains free since it does not enter $\mathcal E$ as a regulated coordinate.

Finally, $\norm{h(p)}_2\le\norm{C_hQ^{-1/2}}_2 y_N$. The ultimate normal-state bound and the distance estimate for $\cC$ give~\eqref{eq:geometric-ultimate}.
\end{proof}

\begin{proof}[Proof of Corollary~\ref{cor:progression}]
Changing the progression law leaves the observer error dynamics unchanged. Differentiating $\xi_\perp$ along the physical dynamics gives $\dot\xi_\perp=A_\perp\xi_\perp+\delta_\perp$ almost everywhere, where
\begin{equation}\label{eq:transverse-perturbation}
\begin{aligned}
\delta_\perp={}&D\xi_\perp(x)G(x)
[\widetilde\kappa(\hat x,t)-\widetilde\kappa(x,t)]\\
&+D\xi_\perp(x)G(x)\delta u+D\xi_\perp(x)E_vd.
\end{aligned}
\end{equation}
Choose $Q_\perp\succ0$ and $\mu_\perp>0$ such that $A_\perp^\top Q_\perp+Q_\perp A_\perp\preceq-2\mu_\perp Q_\perp$. Integrating the feedback derivative along $[x,\hat x]$ at fixed time and reference gives
\[
\norm{\delta_\perp}_{Q_\perp}\le L_{e,\perp}\norm e_P+L_{d,\perp}\bar d+L_{u,\perp}\bar u.
\]
The sensitivity constants in Section~\ref{sec:sensitivity} now use $D\xi_\perp$, $Q_\perp$ and $D_x\widetilde\kappa$ in place of $D\cN$, $Q$ and $D\kappa$, respectively. The suprema are taken uniformly over the admitted state-reference pairs and times.

The progression law affects $\delta_\perp$ through $\widetilde\kappa$, but leaves $A_\perp$ unchanged. Since $\xi_\perp$ is continuous at corrections, the argument of Theorem~\ref{thm:closed-loop} gives the stated estimates and nominal invariance. For all-time solutions satisfying the stated conditions, the ultimate transverse norm is bounded by $H_{\delta,\perp}/\mu_\perp$, where $H_{\delta,\perp}=L_{e,\perp}H_e+L_{d,\perp}\bar d+L_{u,\perp}\bar u$. Selecting the first coordinate of each chain gives $h(p)=C_{h,\perp}\xi_\perp$ and hence the distance bound.
\end{proof}

\bibliographystyle{IEEEtran}
\bibliography{references}

\end{document}